\documentclass[aps,prx,preprint,superscriptaddress,amsmath,amssymb,floatfix,notitlepage,longbibliography]{revtex4-2}
\pdfoutput=1
\usepackage{graphicx,xcolor,amsmath,amssymb,bm,booktabs,microtype}
\usepackage[colorlinks,plainpages=false,linkcolor=blue,urlcolor=blue,citecolor=blue,pdfpagemode=UseNone,pdfstartview=FitBH]{hyperref}
\usepackage{cancel}
\usepackage[normalem]{ulem}

\newcommand{\bro}{Cu$_4$SO$_4$(OH)$_6$}
\newcommand{\gdio}{Cu$_6$[Si$_6$O$_{18}$]$\cdot$6H$_2$O}
\newcommand{\bdio}{Cu$_6$Si$_6$O$_{18}$}
\newcommand{\aeg}{NaFeSi$_2$O$_6$}

\begin{document}

\title{From Quantum Spin Chains to Classical Helimagnets in Natural Magnetic Minerals}

\author{Andrey~Podlesnyak}
\affiliation{Neutron Scattering Division, Oak Ridge National Laboratory, Oak Ridge, Tennessee 37831, USA}
\author{Oleksandr~Prokhnenko}
\affiliation{Helmholtz-Zentrum Berlin f\"ur Materialien und Energie, Hahn-Meitner-Platz 1, Berlin D-14109, Germany}

\begin{abstract}
Low-dimensional and frustrated spin systems, especially large single crystals that are difficult to prepare synthetically, are often found in nature.
This review compares three mineral families: green and black dioptase, Cu$_6$[Si$_6$O$_{18}$]$\cdot$6H$_2$O and Cu$_6$Si$_6$O$_{18}$; brochantite, Cu$_4$SO$_4$(OH)$_6$; and aegirine, NaFeSi$_2$O$_6$.
These compounds span spin-$1/2$ chain physics and large-spin helical magnetism.
The comparison focuses on how the hierarchy of intrachain, interchain, and anisotropic interactions determines magnetic dimensionality, ordered states, and spin dynamics.
The dehydrated black dioptase shows how the removal of water from the structure changes the exchange hierarchy of Cu$^{2+}$ spin-$1/2$ spiral chains.
Compared with green dioptase, it has stronger intrachain exchange, much weaker interchain coupling, reduced ordered moment, and continuum-like spinon excitations.
Another spin-1/2 system, brochantite, shows a commensurate noncollinear magnetic order, while its excitations are incommensurate because of a uniform Dzyaloshinskii-Moriya interaction. High-field measurements reveal anisotropic transitions and short-range correlations beyond the minimal XXZ-chain model.
In aegirine, a Fe$^{3+}$ spin-5/2 pyroxene, spin-wave measurements reveal a three-dimensional exchange network within a chain-like crystal structure.
Magnetic field drives a helix-to-fan-to-collinear evolution controlled by anisotropic exchange.
These minerals show how neutron scattering distinguishes structural from magnetic dimensionality and identifies the interactions that select ordered and field-induced states.
\end{abstract}


\maketitle

\section{Introduction}

Low-dimensional and frustrated magnetic materials have been one of the central subjects of condensed-matter physics due to the presence of significant quantum many-body effects.
Reduced dimensionality, competing exchange interactions, and spin anisotropy can strongly enhance quantum fluctuations and modify conventional long-range magnetic order.
One of the most important examples is the spin-1/2 antiferromagnetic (AFM) Heisenberg chain, whose exact solution goes back to Bethe~\cite{Bethe1931}, and whose excitation spectrum is governed by fractionalized spinon quasiparticles rather than conventional magnons~\cite{Cloizeaux1962, Faddeev1981, Tennant1995, Mourigal2013}.
In real materials, weak interchain coupling and deviations from the ideal isotropic chain model further modify this physics, leading to dimensional crossover, long-range ordering, and spinon confinement~\cite{Lake2005, Lake2010, Wu2019}.

Low-dimensional and frustrated magnets cover a broad range of behavior, from spinon continua in spin-$1/2$ chains to field-induced Bose-Einstein condensation of magnetic quasiparticles and quantum-disordered or spin-liquid states~\cite{Giamarchi2008,Zapf2014,Balents2010}.
Competing exchange interactions and anisotropy can further stabilize helical spin structures, spin-driven multiferroicity, and other field-induced magnetic phases~\cite{Yoshimori1959, Nagamiya1968, Kimura2003, Katsura2005, Cheong2007}.
In addition, antisymmetric Dzyaloshinskii-Moriya (DM) interactions, first introduced to explain weak ferromagnetism in antiferromagnets~\cite{Dzyaloshinsky1958, Moriya1960}, can favor spin canting, chiral spin correlations, and noncollinear magnetic order.
In real materials, idealized spin models often have to be extended to include weak interchain coupling and anisotropic exchange and to account for local symmetry and the effects of an external magnetic field.

Nature sometimes provides magnetic materials that are difficult, or even impossible, to prepare in the laboratory as large high-quality single crystals.
This is especially important for neutron-scattering experiments, where relatively large samples are often required because of the weak interaction of neutrons with matter.
Although synthetic compounds usually offer better control of chemical composition and sample reproducibility, many magnetic systems can still be studied in single-crystal form only because suitable crystals are found in nature.
As a result, natural minerals have again attracted attention in the magnetism community as model systems for studying quantum and frustrated magnetism~\cite{Inosov2018}.
In many cases, their crystal structures contain low-dimensional motifs, such as spin chains, ladders, kagome layers, or triangular networks, while weak interactions between these units stabilize long-range order at low temperature.
This combination makes them especially useful for studying the crossover between idealized low-dimensional models and real three-dimensional magnetic materials.

In this review, we compare three mineral families comprising four compounds: green and black dioptase, Cu$_6$[Si$_6$O$_{18}$]$\cdot$6H$_2$O and Cu$_6$Si$_6$O$_{18}$; brochantite, Cu$_4$SO$_4$(OH)$_6$; and aegirine, NaFeSi$_2$O$_6$.
The common issue is the relation between chain-like structural motifs and the magnetic networks selected by the exchange hierarchy.
Black dioptase lies closest to the spin-$1/2$ Heisenberg-chain limit~\cite{Podlesnyak2019}.
Green dioptase and brochantite retain dominant chain correlations, but transverse exchange and anisotropic interactions stabilize three-dimensional ordered states~\cite{Nikitin2023, Nikitin2023-II,Prokhnenko2026_brochantite}.
In aegirine, the interchain exchange is comparable to or larger than the intrachain coupling, so the chain-like pyroxene structure supports a three-dimensional magnetic network~~\cite{Jodlauk2007, Baum2015,Prokhnenko2025}.

The spin value provides a second connection between these compounds.
The Cu-based minerals dioptase and brochantite are spin-$1/2$ quantum magnets with reduced ordered moments, strong renormalization, and continuum-like spectral weight.
Aegirine contains Fe$^{3+}$ ions with $S=5/2$ and is well described by a semiclassical spin-wave model.
Across all four compounds, magnetic field exposes anisotropic terms that are difficult to determine from zero-field bulk measurements alone.

The following sections examine hydration-controlled dimensionality in dioptase, incommensurate spin dynamics arising from a commensurate magnetic structure in brochantite, and three-dimensional helical magnetism in aegirine.

\begin{figure}[t!]
\centering
\includegraphics[width=0.7\textwidth]{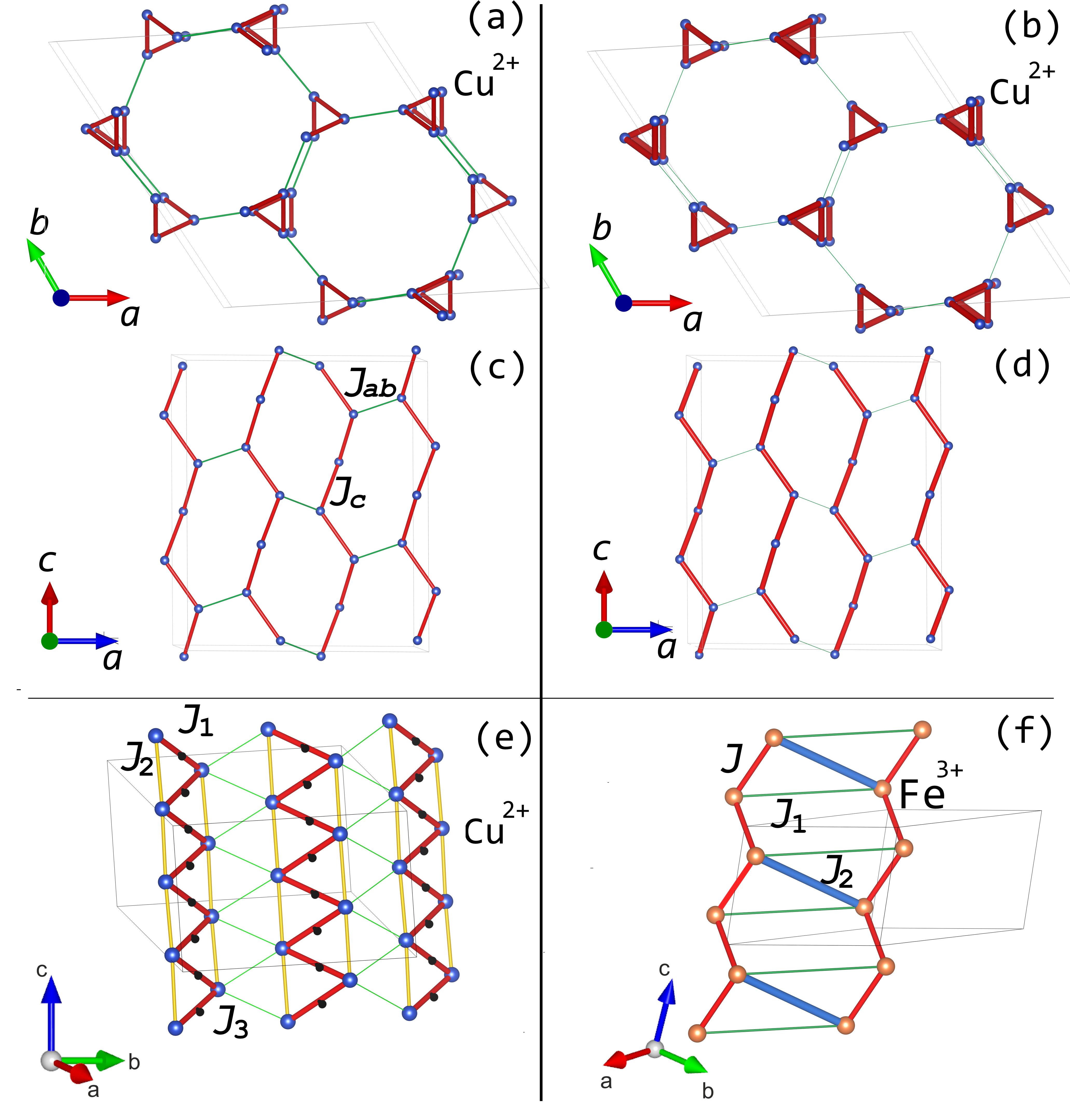}
\caption{
Schematic magnetic exchange networks of the natural minerals discussed in this review.
(a,c) Green dioptase \gdio\ and (b,d) black dioptase \bdio, shown in projections onto the $ab$ and $ac$ planes, respectively.
The dominant intrachain coupling $J_c$ is shown in red and the interchain coupling $J_{ab}$ in green.
Dehydration strongly reduces the relative importance of $J_{ab}$ and brings black dioptase closer to the quasi-one-dimensional limit.
(e) Brochantite \bro~with red bonds denoting the dominant zigzag-chain coupling $J_1$, yellow bonds the secondary intrachain path $J_2$, and green bonds weaker transverse couplings.
Black arrows indicate the uniform DM vectors on the $J_1$ bonds.
(f) Aegirine \aeg, with intrachain exchange $J$ shown in red and the two interchain exchanges $J_1$ and $J_2$ in green and blue, respectively.
Bond thickness indicates the relative exchange strength within each material and should not be compared quantitatively between different panels.
}
\label{fig:networks}
\end{figure}

\section{Magnetic Networks, Dimensionality, and Experimental Probes}

Figure~\ref{fig:networks} compares the magnetic exchange networks of the four compounds discussed in this review.
All of them contain chain-like structural units, but the hierarchy between intrachain and transverse interactions is very different.
In green dioptase, AFM spiral chains are coupled by a sizable FM interchain interaction, forming a low-coordination three-dimensional network.
Dehydration strongly reduces the interchain coupling in black dioptase and brings the system close to the quasi-one-dimensional spin-$1/2$ chain limit.
Brochantite has a dominant exchange path along zigzag Cu chains and much weaker transverse interactions, giving quasi-one-dimensional spin dynamics despite the three-dimensional commensurate ordered state.
Aegirine represents the opposite limit, where the intrachain and interchain exchanges are comparable and form a three-dimensional frustrated network.

These examples show that structural and magnetic dimensionality are not equivalent.
A chain-like crystal structure leads to quasi-one-dimensional magnetism only when the transverse exchange is sufficiently weak.
The comparison also spans different spin regimes, from Cu$^{2+}$ spin-$1/2$ systems dioptase and brochantite with strong quantum effects to the Fe$^{3+}$, $S=5/2$, magnet aegirine, whose low-energy excitations are well described by spin-wave theory.
Determining which limit applies requires information about both the static magnetic structure and the excitation spectrum.

A combination of bulk measurements and neutron scattering is required to establish these magnetic networks experimentally.
Susceptibility and specific heat determine ordering temperatures and reveal short-range correlations, while high-field magnetization gives access to anisotropy, field-induced transitions, and saturation fields.
However, these measurements cannot uniquely determine the magnetic structure or the exchange network.

Elastic neutron scattering gives direct information about the magnetic propagation vector (magnetic periodicity) and establishes the ordered spin arrangement.
Positions of magnetic Bragg peaks indicate whether the magnetic order is commensurate or incommensurate, while temperature dependence of their intensities gives the magnetic order parameter.
In some cases, such as brochantite, where the magnetic propagation vector is ${\bf k}=0$ and the ordered moment is strongly reduced by quantum fluctuations, polarized neutron diffraction becomes very useful as it separates nuclear and magnetic scattering.
Modeling the magnetic structure allows the ordered moment and its direction to be determined.

INS provides the most direct information about the magnetic excitation spectrum and exchange interactions~\cite{Squires2012, Lovesey1984}.
The magnetic contribution to the inelastic neutron-scattering cross section is directly related to the dynamical spin structure factor, which is given by the Fourier transform of the spin--spin correlation function.

\begin{table}[t]
\centering
\footnotesize
\setlength{\tabcolsep}{3pt}
\caption{\label{tab:minerals_comparison}Comparison of the magnetic networks and spin dynamics of the natural minerals discussed in this review.}
\begin{tabular}{@{}p{0.16\linewidth}p{0.09\linewidth}p{0.19\linewidth}p{0.19\linewidth}p{0.29\linewidth}@{}}
\hline\hline
Mineral & Ion/spin & Structural motif & Magnetic dimensionality & Characteristic excitations \\
\hline
Green dioptase,\newline Cu$_6$[Si$_6$O$_{18}$]\allowbreak$\cdot$6H$_2$O &
Cu$^{2+}$ ($S=1/2$) &
Spiral Cu chains coupled through Cu$_2$O$_6$ units &
Low-coordination three-dimensional network of coupled chains &
Renormalized spin-wave excitations characteristic of a quantum $S=1/2$ antiferromagnet with sizable interchain coupling~~\cite{Janson2010,Podlesnyak2016}. \\[6pt]

Black dioptase, \bdio &
Cu$^{2+}$ ($S=1/2$) &
Spiral Cu chains with strongly reduced interchain coupling &
Quasi-one-dimensional &
Broad continuum-like magnetic response associated with spinon excitations, with weak transverse dispersion and a small anisotropy gap~~\cite{Law2010,Podlesnyak2019}. \\[6pt]

Brochantite, \bro &
Cu$^{2+}$ ($S=1/2$) &
Zigzag Cu chains connected by weaker transverse exchange paths &
Quasi-one-dimensional dynamics with three-dimensional commensurate order &
Gapped magnon-like branches with incommensurate minima shifted by a uniform DM interaction, together with higher-energy continuum-like scattering~~\cite{Nikitin2023,Prokhnenko2026_brochantite}. \\[6pt]

Aegirine, \aeg &
Fe$^{3+}$ ($S=5/2$) &
Chains of edge-sharing FeO$_6$ octahedra connected by two interchain exchange paths &
Three-dimensional frustrated exchange network &
Well-defined spin-wave excitations described by LSWT; magnetic field produces branch splitting and spectral-weight redistribution~~\cite{Prokhnenko2025,Prokhnenko2026_aegirine}. \\
\hline\hline
\end{tabular}
\end{table}

In the following, \(S({\bf Q},\omega)\) denotes the corresponding magnetic response measured in a given scattering geometry.
In ordered magnets, the dispersion, spectral weight, and energy gaps of the excitations can often be analyzed using LSWT.
This approach works especially well for large-spin systems such as aegirine, where Fe$^{3+}$ carries spin $S=5/2$.
For spin-$1/2$ chain systems, excitations are not always conventional magnons.
In an ideal AFM Heisenberg chain, the magnetic response forms a broad continuum associated with fractionalized spinon excitations~\cite{Cloizeaux1962,Faddeev1981,Tennant1995,Mourigal2013}.
Weak interchain coupling and anisotropy can then modify this response by transferring spectral weight, opening gaps, or partially confining spinons~\cite{Lake2005,Lake2010,Wu2019}.

Magnetic-field measurements provide an additional sensitive test of the microscopic model.
Magnetic field changes the balance between exchange interactions, anisotropy, and Zeeman energy.
In green dioptase, high-field neutron diffraction shows that the spin-flop-like anomaly is a broad crossover caused by local easy-axis directions.
In brochantite, high-field magnetization, specific heat, polarized neutron diffraction, and nuclear magnetic resonance (NMR) reveal field-induced states that cannot be explained by a single dominant chain interaction.
In aegirine, a field applied within the spin-rotation plane of the helix suppresses the incommensurate component and drives the system toward a fan-like and then collinear state.
Field-dependent measurements help to construct phase diagrams and test which terms in the spin Hamiltonian are essential.
The main structural and magnetic characteristics of the four compounds are summarized in Table~\ref{tab:minerals_comparison}.
The comparison emphasizes that similar chain-like structural motifs can correspond to very different magnetic dimensionalities and excitation spectra.

\section{Dioptase: Hydration-Controlled Spin-$1/2$ Chain Magnetism}
\label{Sec:Dio}

Dioptase is a natural Cu$^{2+}$ spin-$1/2$ system in which hydration changes the magnetic exchange hierarchy.
The material exists in two closely related forms.
The hydrated green compound, \gdio, is a well-known gem mineral~\cite{Janson2010}, while the fully dehydrated black compound, \bdio, is obtained by removing water from the structure~\cite{Breuer1988,Wintenberger1993,Law2010}.
Both compounds are based on the same copper-silicate framework and contain magnetic Cu$^{2+}$ ions with spin $S=1/2$.
However, as discussed below, the removal of water changes the exchange hierarchy in a very strong way.
The same copper-silicate framework therefore gives access to two different magnetic regimes, a coupled-chain system in the hydrated compound and a much more one-dimensional Heisenberg system after dehydration.

\subsection{Green dioptase: structure and magnetic excitations}

\begin{figure}[t!]
\centering
\includegraphics[width=0.6\textwidth]{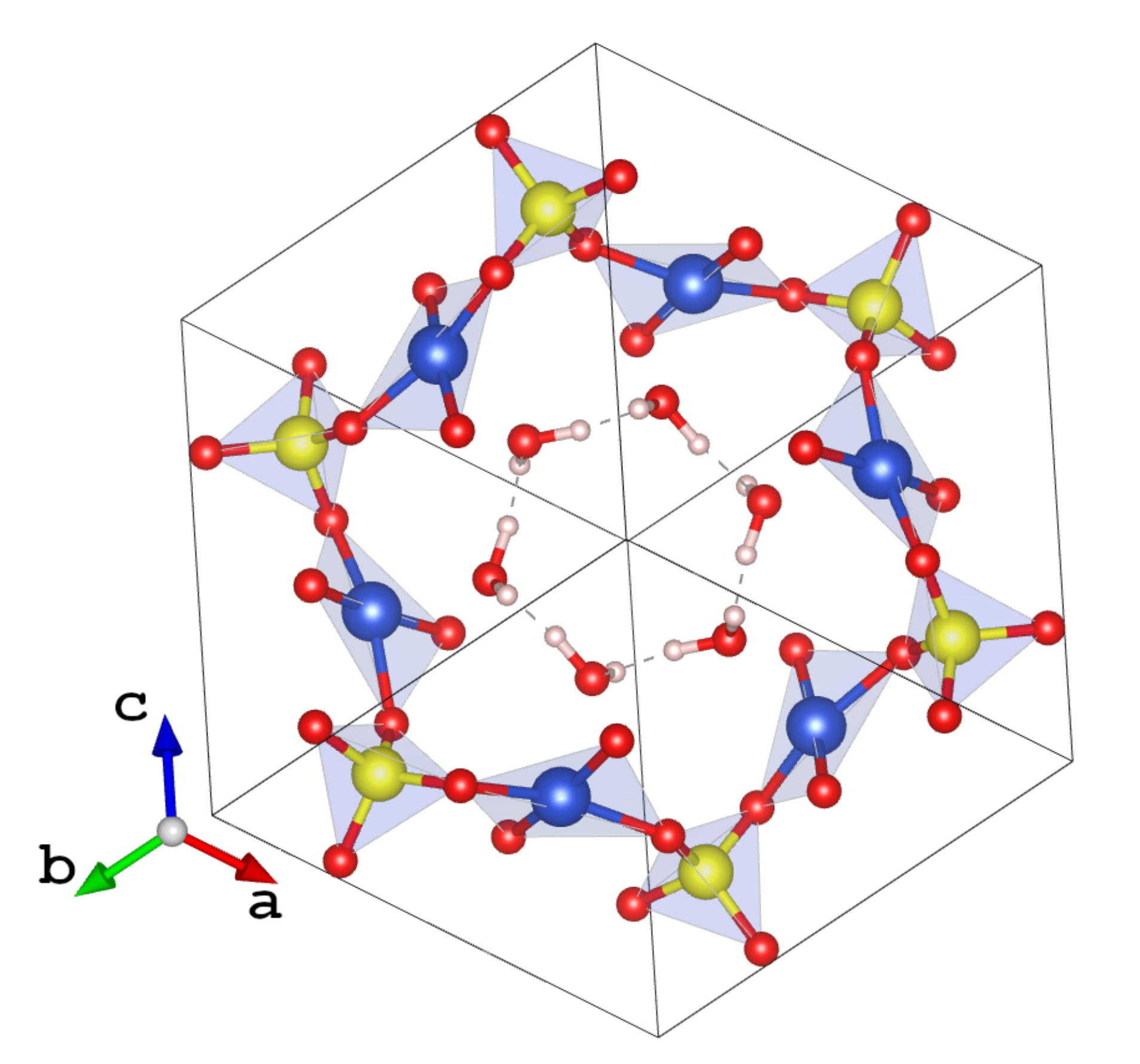}
\caption{
Crystal structure of green dioptase \gdio.
Cu, Si, O, and H atoms are shown in blue, yellow, red, and blush, respectively.
The Cu$^{2+}$ ions form spiral chains along the crystallographic $c$ axis, while neighboring chains are connected through Cu$_2$O$_6$ units.
Water molecules complete the elongated oxygen coordination of the Cu$^{2+}$ ions.
}
\label{fig:green_dioptase_structure}
\end{figure}

Green dioptase crystallizes in the rhombohedral space group $R\bar{3}$ with lattice parameters $a=14.566$~\AA\ and $c=7.778$~\AA~~\cite{Ribbe1977}.
The crystal structure, shown in Fig.~\ref{fig:green_dioptase_structure}, consists of corrugated Si$_6$O$_{18}$ rings interconnected by Cu$^{2+}$ ions~\cite{Ribbe1977,Belokoneva2002}.
The Cu ions are coordinated by oxygen in Jahn-Teller distorted octahedra, with two longer bonds involving water molecules.
The CuO$_4$ plaquettes form spiral chains along the crystallographic $c$ axis, and neighboring chains are connected through edge-sharing Cu$_2$O$_6$ dimers.
Each Cu ion has two nearest neighbors along the spiral chain and one nearest neighbor in the transverse direction.
The spin lattice has coordination number three. This small number of bonds is central to the magnetic behavior.

Early studies of green dioptase already indicated that this compound is not a simple three-dimensional antiferromagnet.
NMR and specific-heat measurements suggested the presence of an AFM transition, but the reported transition temperatures varied in the early literature.
A thermodynamic study by Kiseleva {\it et al.} found a sharp heat-capacity anomaly at $T_{\rm N}=14.5$ K, which was assigned to AFM ordering of the Cu$^{2+}$ moments~\cite{Kiseleva1993}.
Later single-crystal neutron diffraction by Belokoneva {\it et al.} determined the magnetic structure below $T_{\rm N}=15.9$ K~\cite{Belokoneva2002}.
The magnetic propagation vector was found to be ${\bf k}=(0,0,3/2)$ in the hexagonal setting, or equivalently $(1/2,1/2,1/2)$ in rhombohedral notation.
The ordered moment was refined to about $0.55~\mu_{\rm B}$, substantially smaller than the full Cu$^{2+}$ moment.
The moments are ordered ferromagnetically within the same level and antiferromagnetically between alternating levels along the chain direction.
They are nearly parallel to the crystallographic $c$ axis, with a small tilt of about $13^\circ$.

This reduced ordered moment, together with the broad maximum in the magnetic susceptibility above $T_{\rm N}$, points to strong quantum fluctuations.
The microscopic origin of these fluctuations was discussed by Janson {\it et al.}, who combined density-functional calculations with quantum Monte Carlo simulations~\cite{Janson2010}.
In the notation used here, their model contains two leading interactions: an intrachain AFM coupling $J_c$ along the spiral chains and an interchain FM coupling $J_{ab}$ within structural Cu$_2$O$_6$ dimers.
This interchain coupling was denoted as $J_d$ in Ref.~\onlinecite{Janson2010}.
Throughout this review we use $J_{ab}$ for consistency with the neutron-scattering notation.
The refined parameters, $J_c\simeq 6.7$~meV and $J_{ab}\simeq -3.2$~meV, reproduce the susceptibility, ordering temperature, magnetic ground state, and reduced sublattice magnetization.

\begin{figure}[th]
\centering
\includegraphics[width=0.7\textwidth]{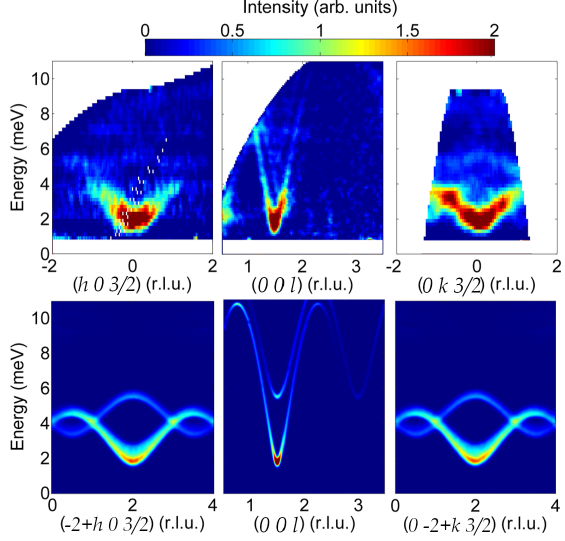}
\caption{
The $\sigma$(Q,E) slices through the four-dimensional inelastic
neutron data sets measured at CNCS in green dioptase at $T =
1.7$~K, showing the dispersion of magnetic excitations along high symmetry
directions. Top: Background-subtracted experimental data.
The integration along the $h$, $k$, or $l$ directions is $\pm 0.1$~r.l.u. Bottom: Simulation, based on the model cross section and the fitted parameter values, and convoluted with the spectrometer resolution, as described in the text. Note that r.l.u. stands for reciprocal lattice units.
Adapted from Ref.~\onlinecite{Podlesnyak2016} with permission from the American Physical Society.}
\label{fig:green_dioptase_INS}
\end{figure}

Several models for green dioptase were proposed before this microscopic picture was established.
Gros {\it et al.} discussed the system in terms of competing intrachain and interchain AFM interactions and suggested proximity to a quantum critical point~\cite{Gros2002}.
The later DFT/QMC analysis showed that the interchain coupling is FM rather than AFM~\cite{Janson2010}. Finally, only the INS measurements can distinguish between different models~\cite{Podlesnyak2016}. The background-corrected scattering intensity as a function of $Q$ and energy transfer along selected high-symmetry crystal orientations are summarized in Fig.~\ref{fig:green_dioptase_INS}.
The observed spectrum comprises two distinct dispersive magnetic modes, suggesting that the excitations are spin waves and the magnetic structure has two sublattices. Both spin-wave modes are gapped with about 1.5~meV at (0, 0, 3/2). The bandwidths of the magnetic excitations are very different parallel and perpendicular to $L$. The larger bandwidth along $L$ suggests that $J_c > J_{ab}$.

The observed INS data have been modeled by means of LSWT using the following minimal Hamiltonian
\begin{eqnarray}
\mathcal{H} &=& \sum_{{\langle i,j \rangle}_c} J_c \mathbf{S}_i \cdot \mathbf{S}_j + \Delta J_c S^z_i S^z_j + \sum_{{\langle i,j \rangle}_{ab}} J_{ab} \mathbf{S}_i \cdot \mathbf{S}_j
\label{Ham_Green}
\end{eqnarray}

where the summations run over ${\langle i,j \rangle}_c$, and ${\langle i,j \rangle}_{ab}$, i.e. bonds along the chains and in the $ab$ plane,
respectively. The observed spin-wave gap can be alternatively reproduced using an easy axis anisotropy on every Cu$^{2+}$ ion. The fitting results yield $J_{ab} =$ -1.2(1), $J_c =$ 10.6(1), and $\Delta Jc =$ 0.14(1) meV. Scaling the intensities of the calculated spin waves to agree with the experiment [Fig.~\ref{fig:green_dioptase_INS} (bottom panel)], one gets a perfect reproduction of both the shape of the spin-wave dispersion for each of the three high-symmetry directions and their relative intensities~\cite{Podlesnyak2016}.

The strongly reduced calculated sublattice magnetization, $\approx 0.39~\mu_{\bf B}$, is compatible with a reduced N\'eel temperature, $T_{\rm N}$ = 14.5 K $\ll J_c$, and can be explained by the presence of quantum spin fluctuations.
Overall, these results clearly establish green dioptase as a coupled spin-1/2 AFM chain system with sizable quantum fluctuations and ferromagnetic interchain coupling in agreement with Refs.~\onlinecite{Belokoneva2002, Janson2010}.

\subsection{High-field crossover in green dioptase}

The field response of green dioptase \gdio\ provides an additional test of the microscopic model and helps clarify the magnetic behavior of the system.
Ohta~{\it{et al.}} reported a spin-flop transition in a magnetic field of about 13~T applied along the c axis at 1.5 K~\cite{Ohta2009}.

In a classical uniaxial antiferromagnet, the spin-flop transition is expected to be a first-order transition from a low-field N\'eel state to a high-field spin-flop state~\cite{Yamashita1972,Rohrer1975,King1979}.
In green dioptase, this simple picture is modified by the local symmetry of the Cu sites.
The ordered moments are tilted by about $13^\circ$ from the crystallographic $c$ axis~\cite{Belokoneva2002}.
This tilt follows the local CuO$_4$ plaquette geometry, so a field applied along the crystallographic $c$ direction is not exactly parallel to all local easy axes.

The magnetic model of green dioptase discussed in the previous subsection  describes it as consisting of AFM spin chains coupled ferromagnetically.
This topology explains the zero-field magnetic structure and the magnetic excitation spectrum.
The field response is controlled by the anisotropic part of the Hamiltonian and by the local orientation of the easy axes.

Indeed, neutron diffraction measurements in fields up to 21~T, combined with magnetization measurements up to 30~T, showed that the magnetization  anomaly is not a classical spin-flop transition~\cite{Prokhnenko2021}.
For $H\parallel c$, the magnetization has a clear anomaly at $\mu_0H^\ast=12.2$~T at 1.5~K.
For $H\perp c$, it changes almost linearly.
At the same time, the magnetic Bragg intensities evolve smoothly through $H^\ast$.
No change of the propagation vector is observed, and no additional magnetic reflections appear.
The magnetic periodicity remains unchanged across the spin-flop-like anomaly.

\begin{figure}[th]
\centering
\includegraphics[width=0.90\textwidth]{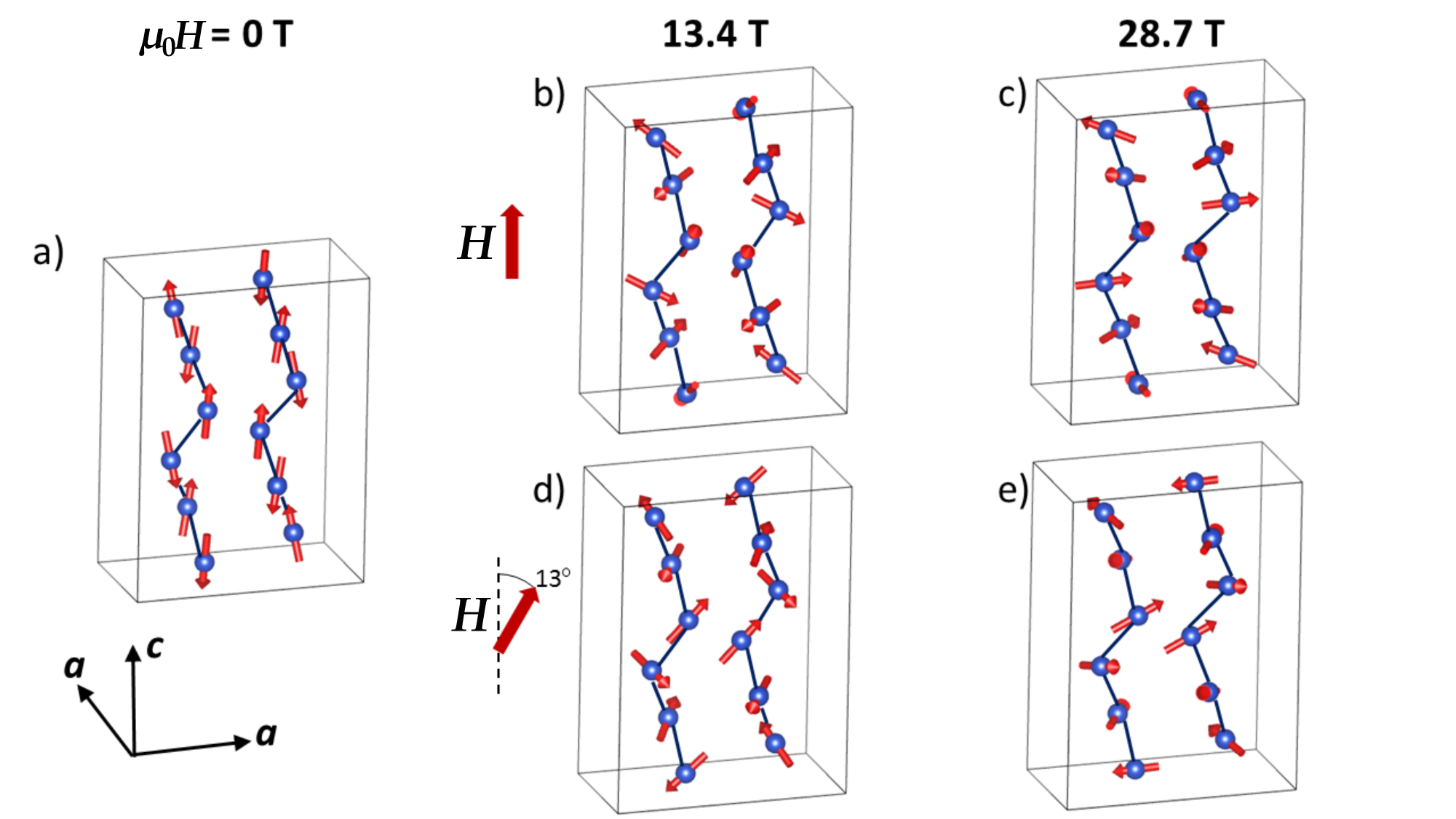}
\caption{
Calculated magnetic structures of green dioptase \gdio\ in magnetic field.
Panel (a) shows the zero-field magnetic structure.
Panels (b,c) show the high-field structures for the idealized geometry $H\parallel c$.
Panels (d,e) show the calculated structures for the experimental neutron-diffraction geometry, where the field was tilted by about $13^\circ$ from the $c$ axis.
The calculated structures show the gradual evolution from a deformed N\'eel state to a deformed spin-flop state through a broad crossover.
Adapted from Ref.~\onlinecite{Prokhnenko2021} with permission from the American Physical Society.}
\label{fig:green_dioptase_field}
\end{figure}

The microscopic interpretation is shown in Fig.~\ref{fig:green_dioptase_field}.
The low-field state is close to the zero-field N\'eel structure, already slightly deformed by the local easy-axis geometry.
With increasing field, the spin directions rotate gradually.
Around $H^\ast$, the system crosses over to a high-field deformed spin-flop state.
The high-field structure differs from the spin-flop state of a simple two-sublattice antiferromagnet.
The local easy axes have different orientations, and the magnetic moments remain nonequivalent.

This behavior is well described by a model of ferromagnetically coupled AFM XXZ spin-$1/2$ chains with local easy axes~\cite{Prokhnenko2021}.
In an ideal XXZ antiferromagnet with all easy axes parallel, a first-order spin-flop transition requires very accurate field alignment because even a small transverse field component rounds the transition into a crossover.
In green dioptase, such transverse components are intrinsic because local easy axes are tilted from the crystallographic $c$ axis and rotate from site to site.
The spin-flop-like anomaly in magnetization corresponds to a continuous reorientation of the spin structure, which can be resolved only by neutron diffraction.

\subsection{Dehydration and black dioptase}

The dehydration of green dioptase produces black dioptase, \bdio.
This transformation has been known for a long time and was studied by thermal and structural methods~\cite{Breuer1988,Breuer1989,Kiseleva1993}.
The fully dehydrated compound retains the framework-type crystal structure of the hydrated parent compound, but the water molecules are removed.
As a result, the unit-cell volume decreases by more than 2$\%$ and the local Cu environment changes from elongated octahedral to nearly square-planar coordination.
This modifies the Cu-Cu distances, the Cu-O-Cu bond angles, and therefore the magnetic superexchange paths.

The first direct comparison between green and black dioptase was reported by Wintenberger {\it et al.}~\cite{Wintenberger1993}.
They found that both compounds are antiferromagnetic, but that the broad maximum in the magnetic susceptibility shifts from about 40-50~K in green dioptase up to about 110~K in black dioptase.
This maximum should not be associated with the N\'eel temperature.
It reflects the onset of short-range AFM correlations and therefore the dominant intrachain exchange scale.
Later, heat-capacity and neutron-scattering studies showed that the actual long-range ordering temperature is much lower, about 15-16~K in green dioptase and about 5-7~K in black dioptase~\cite{Belokoneva2002, Law2010, Podlesnyak2019}.
This result shows that black dioptase has a higher intrachain energy scale but a lower ordering temperature, suggesting that dehydration enhances $J_c$ while strongly suppressing the coupling between chains.

A quantitative description of black dioptase was given by Law {\it et al.}~\cite{Law2010}.
Using susceptibility, specific heat, single-crystal x-ray diffraction, and spin-dimer analysis, they showed that the exchange path along the corner-sharing CuO$_4$ plaquettes is much stronger than the exchange path through the edge-sharing Cu$_2$O$_6$ dimers.
The susceptibility is well described by the uniform spin-$1/2$ AFM Heisenberg-chain model with an intrachain exchange of about 15.0~meV, whereas the interchain coupling is only of the order of a few kelvin.
The specific heat shows a broad anomaly near 5~K, assigned to long-range AFM ordering caused by this weak interchain coupling.
Only a small part of the magnetic entropy is released at the transition, indicating that most of it is already removed by short-range correlations at higher temperature.

Thus, dehydration changes the exchange hierarchy rather than uniformly rescaling all magnetic interactions.
It increases the dominant AFM coupling along the spiral chains and at the same time strongly reduces the coupling between chains.
This sensitivity is expected for Cu-O-Cu superexchange paths close to the crossover between AFM and FM contributions, as described by the Goodenough-Kanamori-Anderson rules~\cite{Goodenough1955,Kanamori1959,Anderson1950}.

\subsection{Magnetic excitations in black dioptase}

Thermodynamic measurements and electronic-structure analysis have already suggested that black dioptase is close to a spin-$1/2$ AFM chain, but the decisive information comes from INS.
Single-crystal neutron diffraction and INS showed that black dioptase orders antiferromagnetically below $T_{\rm N}=6.7$~K with the propagation vector ${\bf k}=(0,0,3/2)$~\cite{Podlesnyak2019}.
The ordered moment is only $0.26(2)~\mu_{\rm B}$, strongly reduced compared with the full Cu$^{2+}$ moment, which indicates strong quantum fluctuations.

\begin{figure}[th]
\centering
\includegraphics[width=0.8\textwidth]{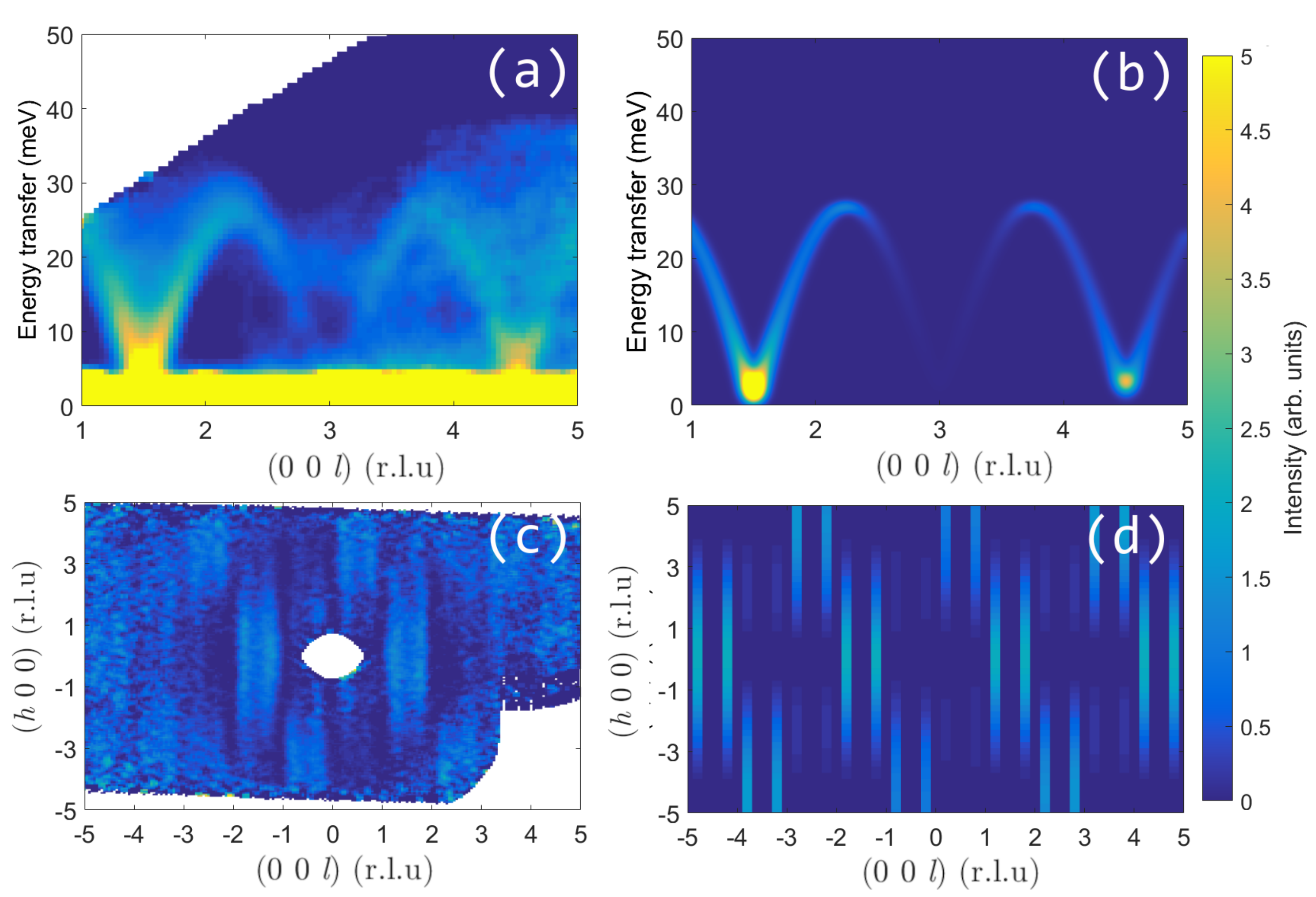}
\caption{
Magnetic excitation spectrum and quasi-one-dimensional character of black dioptase \bdio~at 1.7~K.
(a) INS intensity measured along the $(0\ 0\ l)$ direction, showing a broad continuum-like magnetic response extending up to about 30~meV.
(b) Corresponding calculated spectrum based on the spin-wave model used to describe the lower boundary of the excitation continuum.
(c) Constant-energy map of the magnetic scattering in the $(h\ 0\ l)$ plane, integrated over $\hbar\omega = 6$-$8$~meV.
(d) Corresponding calculated intensity map.
The nonuniform, checkerboard-like intensity distribution originates from the spiral, or buckled, geometry of the Cu chains and reflects the magnetic structure factor rather than a sizable transverse dispersion.
Adapted from Ref.~\onlinecite{Podlesnyak2019} with permission from the American Physical Society.}
\label{fig:black_dioptase_ins}
\end{figure}

The magnetic excitation spectrum is shown in Fig.~\ref{fig:black_dioptase_ins}.
The excitations disperse strongly along the chain direction, $(0\ 0\ l)$, and extend up to about 30~meV.
The response is broad and continuum-like instead of forming sharp spin-wave branches.
This is characteristic of a spin-$1/2$ AFM Heisenberg chain, where the elementary excitations are spinons.
Because the measurements were performed below $T_{\rm N}$, weak interchain coupling stabilizes long-range order and partly confines the spinons, but the spectrum still shows the main fingerprints of the quantum-chain regime.

The quasi-one-dimensional character is seen directly in the constant-energy maps.
As shown in Figs.~\ref{fig:black_dioptase_ins}(c,d), the magnetic signal forms rods along the transverse $h$ direction, with no sizable dispersion perpendicular to the chains within the experimental resolution.
The intensity along these rods is strongly modulated, giving a checkerboard-like pattern.
This modulation mainly reflects the spiral, or buckled, geometry of the Cu chains, which redistributes the neutron-scattering intensity through the magnetic structure factor~\cite{Cabrera2014,Podlesnyak2019}.

High-resolution INS also reveals a gap of about 1.8~meV at the magnetic zone center~\cite{Podlesnyak2019}.
This gap indicates weak easy-axis anisotropy.
Black dioptase therefore remains weakly anisotropic. However, this anisotropy is small compared with the dominant intrachain exchange and does not change the main character of the spectrum.

The intrachain exchange can be estimated from susceptibility and QMC calculations as $J_c=15.77$~meV~\cite{Podlesnyak2019}, in good agreement with the earlier estimate by Law {\it et al.}~\cite{Law2010}.
A fit of the dispersion using LSWT gives a larger value, $J_c\simeq 27$~meV.
This difference is expected for a spin-$1/2$ Heisenberg chain, where quantum renormalization changes the relation between the classical spin-wave dispersion and the true exchange scale by a factor close to $\pi/2$~\cite{Cloizeaux1962}.
The interchain exchange is much weaker, with $J_{ab}/J_c$ of only a few percent.

The reduced ordered moment, continuum-like response, weak transverse dispersion, and small interchain coupling establish black dioptase as a rare natural realization of a weakly coupled spin-$1/2$ AFM chain.
The spiral-chain geometry is important mainly through the neutron-scattering structure factor, while the dominant energy scale remains the intrachain exchange.

\subsection{Comparison of green and black dioptase}

The comparison between green and black dioptase is instructive.
Both compounds contain Cu$^{2+}$ spin-$1/2$ ions arranged in spiral chains and both order antiferromagnetically at low temperature.
However, their exchange hierarchies are very different.
In green dioptase, the interchain coupling is still sizable, and the system is better described as a three-dimensional network of coupled spin chains with low coordination number.
Strong quantum fluctuations are present, but the magnetic excitations are dominated by more conventional magnon-like modes.
In black dioptase, the intrachain exchange is significantly larger, while the interchain coupling is much weaker.
As a result, the ordered moment is smaller, the ordering temperature is lower relative to the dominant exchange scale, and the excitation spectrum shows continuum-like behavior.

Dehydration provides a natural way to tune the magnetic dimensionality without changing the basic copper-silicate framework.
Green dioptase shows that strong quantum fluctuations can appear even in a geometrically three-dimensional spin lattice when the coordination number is small.
Black dioptase goes further toward the one-dimensional limit because the ratio between interchain and intrachain coupling is strongly reduced.
Taken together, these results establish black dioptase as a rare natural realization of a nearly ideal spin-$1/2$ AFM chain with weak interchain coupling, while green dioptase remains an important example of a coupled-chain system with strong quantum fluctuations.

\section{Brochantite: Commensurate Order with Incommensurate Spin Dynamics}
\label{Sec:Bro}

In contrast to dioptase, where the main magnetic network is formed by spiral chains with relatively simple interchain coupling, brochantite has a lower-symmetry zigzag-chain geometry.
For the relevant Cu-Cu exchange paths, the local symmetry does not contain an inversion center at the bond midpoint.
Therefore, in addition to symmetric Heisenberg exchange, antisymmetric DM interactions are symmetry-allowed.
Brochantite is a very unusual system as it combines commensurate static magnetic order with incommensurate spin dynamics.

Brochantite is particularly useful here because the effect of a uniform DM interaction can be followed directly in the magnetic excitation spectrum.
It also provides natural single crystals large enough for neutron scattering, whereas synthetic brochantite is only available as powder or small crystals~\cite{Vilminot2006, Chakkingal2025}.
The results discussed in this section are based on thermodynamic measurements, NMR, neutron diffraction, INS, and LSWT calculations, but they are also related to earlier work on the crystal chemistry and magnetic properties of brochantite~\cite{Helliwell1997, Merlino2003, Vilminot2006}.

\subsection{Crystal structure and Cu zigzag spin chains}

\begin{figure}[t!]
\centering
\includegraphics[width=0.6\textwidth]{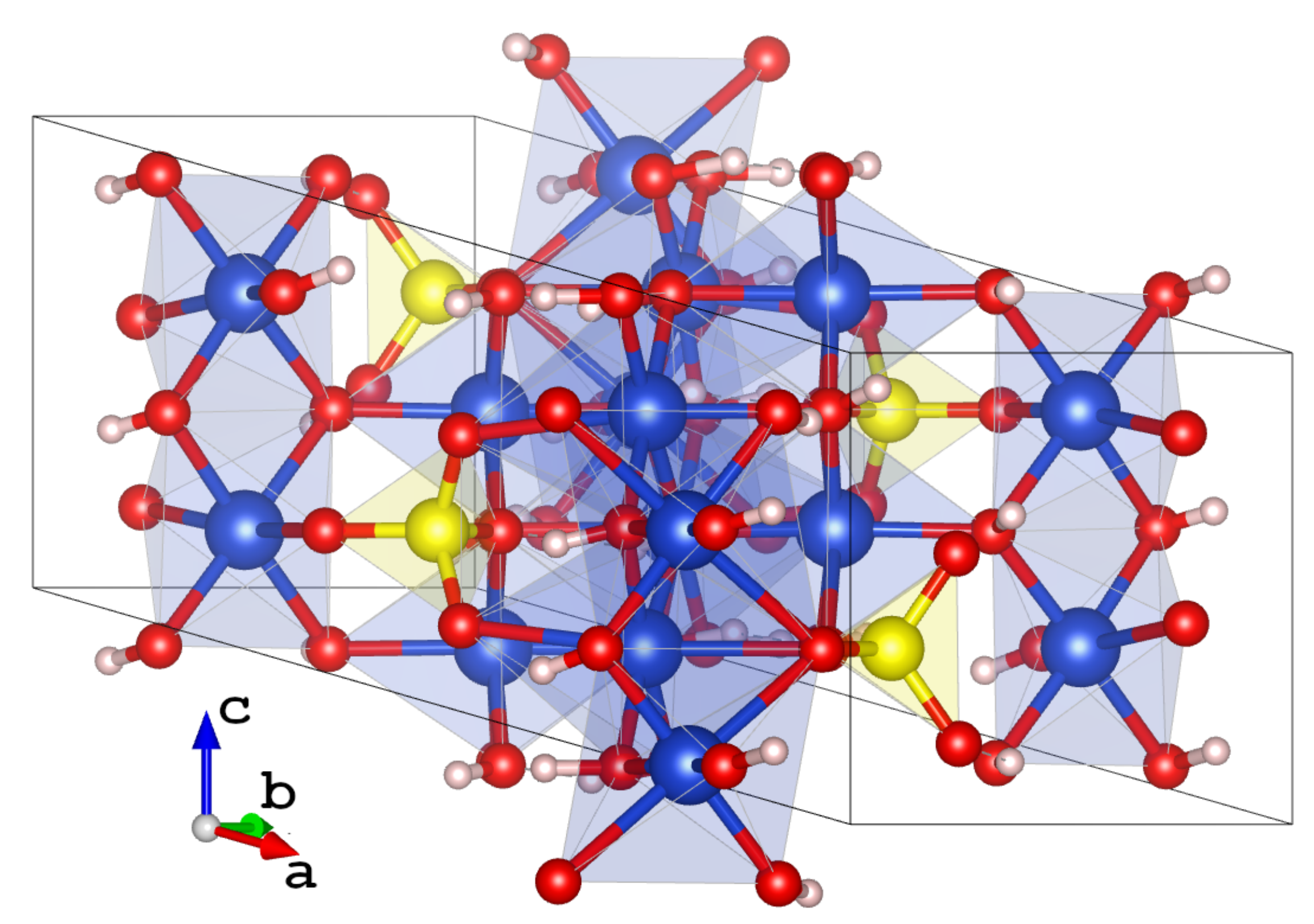}
\caption{
Crystal structure of brochantite \bro.
Cu, S, O, and H atoms are shown in blue, yellow, red, and blush, respectively.
The Cu$^{2+}$ ions form zigzag chains running along the crystallographic $c$ axis through edge- and corner-sharing CuO$_6$ octahedra.
The chains are connected into corrugated layers approximately parallel to the $bc$ plane.
The sulfate groups separate the magnetic sheets along the $a$ direction.
}
\label{fig:broch}
\end{figure}

The most common form of brochantite crystallizes in the monoclinic space group $P2_1/a$ with lattice parameters close to $a=13.14$~\AA, $b=9.86$~\AA, $c=6.02$~\AA, and $\beta\simeq 103^\circ$~\cite{Merlino2003}.
Its structure has an order-disorder character.
Neighboring layers can be stacked in different but nearly equivalent ways, leading to polytypism and stacking disorder~\cite{Merlino2003}.
Recent work on synthetic single crystals reported a different brochantite polytype with similar bulk magnetic behavior~\cite{Chakkingal2025}, while pressure-dependent and DFT-based studies indicate that the dominant-chain magnetic model is robust with respect to these structural variations~\cite{Ginga2025}.
For the present discussion, the essential structural element is the Cu network.
The crystal structure of brochantite is shown in Fig.~\ref{fig:broch}, while the corresponding magnetic exchange network is summarized in Fig.~\ref{fig:networks}(e).

The magnetic Cu$^{2+}$ ions form zigzag chains running along the crystallographic $c$ axis.
These chains are built from edge- and corner-sharing CuO$_6$ octahedra and are further connected into corrugated layers roughly parallel to the $bc$-plane.
Along the $a$ direction, the magnetic units are separated by sulfate groups, which makes the exchange network strongly anisotropic.
This type of structure suggests low-dimensional magnetic behavior.
The actual magnetic dimensionality still has to be checked experimentally, because the crystal structure alone can be misleading.

Brochantite is also chemically close to Zn-brochantite, ZnCu$_3$(OH)$_6$SO$_4$, where the Cu ions form kagome layers and where quantum spin-liquid behavior has been discussed~\cite{Li2014,Gomilsek2016,Gomilsek2017}.
Natural brochantite itself is not a kagome magnet.
Nevertheless, this comparison is useful because it shows how relatively small changes in the Cu-hydroxide network can lead to very different types of spin-$1/2$ magnetism.

\subsection{Commensurate magnetic order}

Bulk measurements show that brochantite orders magnetically at low temperature.
In synthetic powder samples, neutron diffraction and magnetic measurements reported AFM order below about 7.5~K~\cite{Vilminot2006}.
For natural single crystals, magnetization and specific-heat measurements show a transition near 6~K, with a sharp anomaly in $C(T)$ at approximately the same temperature~\cite{Bissengaliyeva2013,Nikitin2023}.
The magnetic susceptibility also contains a broad maximum at much higher temperature, around 60~K, which points to short-range AFM correlations above the ordering temperature~\cite{Nikitin2023}.
 This separation between the short-range correlation scale and the long-range ordering temperature is typical for low-dimensional spin systems~\cite{Bonner1964,Johnston2000}.

Elastic neutron scattering shows that the magnetic order in brochantite is commensurate.
No additional magnetic superlattice reflections appear below $T_{\rm N}$, and the magnetic propagation vector is ${\bf k}=0$. As a result, the magnetic contribution in neutron diffraction appears on top of nuclear Bragg reflections, which makes the structure refinement difficult.
In addition, the ordered Cu moment is reduced, as expected for a spin-$1/2$ system with strong quantum fluctuations.
For this reason, unpolarized neutron diffraction gives only limited information about the magnetic structure, although it clearly establishes the commensurate character of the magnetic order~\cite{Nikitin2023, Nikitin2023-II}.

\begin{figure}[th]
\centering
\includegraphics[width=0.85\textwidth]{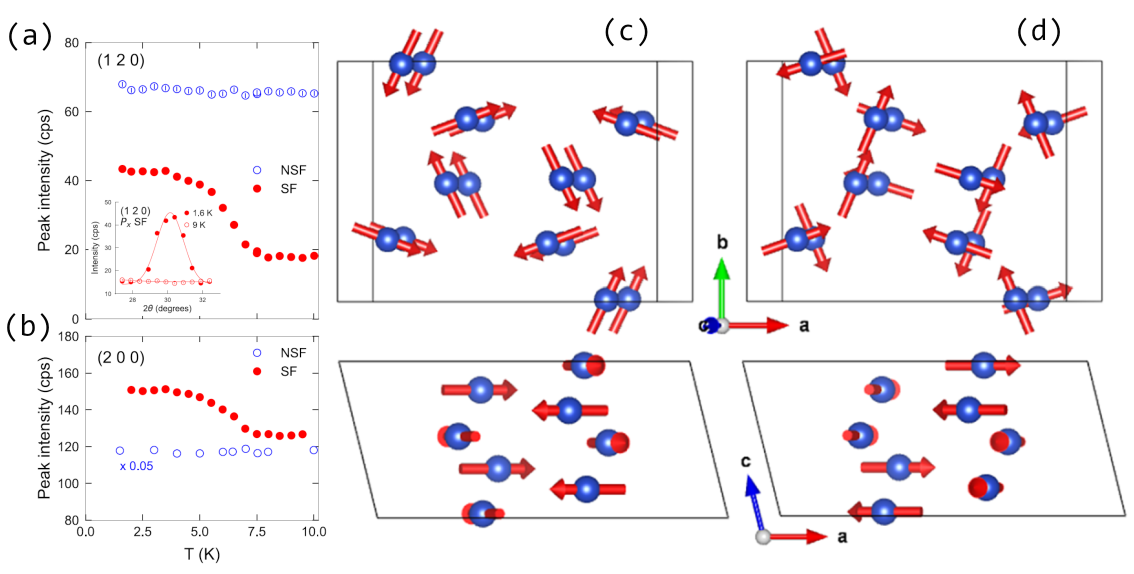}
\caption{
Polarized neutron diffraction and representative magnetic-structure models of brochantite \bro.
(a,b) Temperature dependence of the spin-flip (SF) and non-spin-flip (NSF) intensities for the $(1,2,0)$ and $(2,0,0)$ reflections measured in the $P_x$ polarization channel.
The SF intensity develops below $T_{\rm N}$, while the NSF signal is dominated by nuclear scattering.
(c,d) Two representative magnetic structures obtained from refinement of the polarized neutron data.
The upper parts of panels (c,d) show the structures viewed along the $c^\ast$ axis, while the lower parts show the magnetic unit cells viewed along the $b$ axis.
Only two out of four zigzag chains are shown in the lower panels for clarity.
Adapted from Ref.~\onlinecite{Prokhnenko2026_brochantite}, licensed under Creative Commons Attribution 4.0.}
\label{fig:brochantite_order}
\end{figure}

A more detailed picture was obtained by polarized neutron diffraction on a single crystal~\cite{Prokhnenko2026_brochantite}.
In longitudinal polarization analysis, the non-spin flip (NSF) channel is dominated by nuclear scattering, whereas the spin flip (SF) channel contains the magnetic contribution.
As the selected results in Figs.~\ref{fig:brochantite_order}(a,b) show, magnetic intensity appears in the SF channel below $T_{\rm N}$ on top of the $(1,2,0)$ and $(2,0,0)$ reflections.
Combining all the obtained polarized neutron data one finds that the ordered moments are confined within the $ab$ plane.

The magnetic-structure refinement is not unique, because the number of measured magnetic reflections is limited and the moment size is correlated with the moment direction.
Nevertheless, the physical conclusion is clear.
The ordered state is commensurate and noncollinear, with moments lying in the $ab$ plane.
In the representative solutions shown in Figs.~\ref{fig:brochantite_order}(c,d), the spin directions within the zigzag chains are rotated by roughly $90^\circ$ with respect to each other.
This result revises the simpler collinear picture suggested by earlier unpolarized neutron diffraction~~\cite{Nikitin2023, Nikitin2023-II}.

\subsection{Incommensurate spin dynamics}

INS shows the mismatch between static and dynamic correlations in brochantite.
The static order is commensurate, whereas the spin dynamics is not. 
If brochantite were a simple commensurate antiferromagnet, one would expect the lowest magnetic excitations to have their minima at the commensurate magnetic zone center.
Instead, the excitation minima are shifted to incommensurate positions along the chain direction.
The static order and the low-energy dynamics are characterized by different wave vectors.

\begin{figure}[th]
\centering
\includegraphics[width=0.8\textwidth]{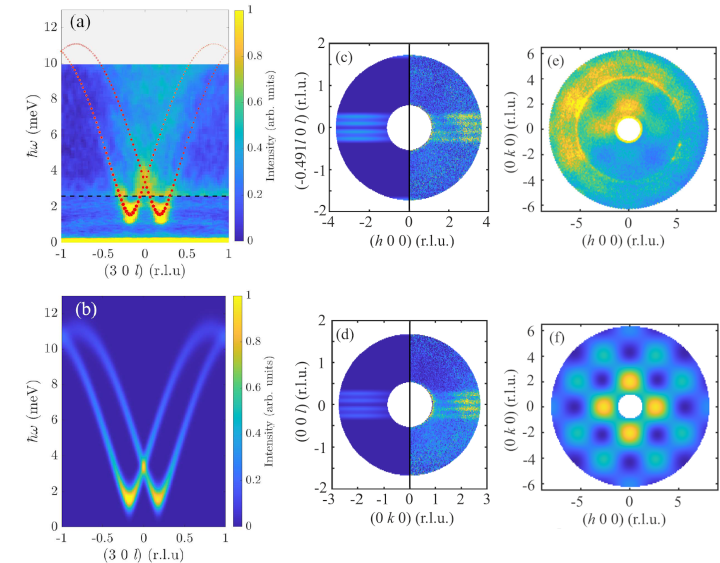}
\caption{
Magnetic excitation spectrum and quasi-one-dimensional spin dynamics in brochantite \bro~at 1.7~K and zero field.
(a) INS spectrum measured along the chain direction in the magnetically ordered state.
The excitation minima are shifted from the commensurate zone center to incommensurate positions near $l=\pm 0.19$ r.l.u.
(b) Corresponding LSWT calculation using the fitted spin Hamiltonian with symmetric exchange, easy-axis anisotropy, and uniform DM interaction.
(c,d) Constant-energy slices measured in two scattering planes and integrated over $E=[2.2-2.5]$~meV.
The left and right parts of each panel show the LSWT calculation and experimental data, respectively.
The magnetic intensity is almost dispersionless along the transverse $h$ and $k$ directions, demonstrating the quasi-one-dimensional character of the dominant spin correlations.
(e) Constant-energy slice in the $(h k 0)$ plane integrated over $E=[2.5-4.5]$~meV.
(f) Corresponding LSWT calculation.
The checkerboard-like intensity pattern in panels (e,f) reflects the structure factor of the zigzag Cu chains and the associated Brillouin-zone folding, rather than a sizable transverse dispersion.
Adapted from Ref.~\onlinecite{Nikitin2023}, licensed under Creative Commons Attribution 4.0.}
\label{fig:brochantite_dynamics}
\end{figure}

The experimental spectrum is shown in Fig.~\ref{fig:brochantite_dynamics}.
The excitations disperse strongly along the $l$ direction, corresponding to the Cu-chain direction, and extend to energies of several meV.
At the same time, the dispersion along the transverse $h$ and $k$ directions is much weaker.
This is clearly seen in the constant-energy slices in Figs.~\ref{fig:brochantite_dynamics}(c,d), where the magnetic intensity forms nearly horizontal streaks.
Within the experimental resolution, the mode energy changes very little when moving perpendicular to the chains.
This demonstrates that the dominant spin correlations in brochantite are quasi-one-dimensional.

The essential observation is the position of the low-energy minima.
As shown in Fig.~\ref{fig:brochantite_dynamics}(a), they occur at approximately $l=\pm0.19$ r.l.u., away from the commensurate position $l=0$.
This shift is the experimental fingerprint of incommensurate spin dynamics.
Brochantite orders with a commensurate propagation vector, while its excitations carry the tendency toward an incommensurate spiral.
This is the key difference between brochantite and a conventional collinear antiferromagnet.

The low-energy modes are relatively sharp and can be treated as magnon-like excitations of the ordered state.
A finite gap of about 1~meV is also observed, showing that anisotropic interactions are present.
This gap is important because it fixes the low-energy scale of the anisotropy and later becomes relevant for the magnetic-field response.

The commensurate Bragg peak and the shifted inelastic minima correspond to different components of the magnetic response.
The Bragg intensity at $l=0$ and $\hbar\omega=0$ arises from the static ordered moment, whereas the spin-wave branches describe transverse fluctuations around this state.
The easy-axis anisotropy opens a finite gap, while the uniform DM interaction shifts the two oppositely polarized branches to $l=\pm q_{\rm DM}$.
The shifted branches therefore pass through the commensurate wave vector at finite energy rather than softening to zero there.
The usual correspondence between the ordering wave vector and a zero-energy magnon minimum applies to a gapless Goldstone mode and is removed here by the easy-axis anisotropy.
The measured gap is $\Delta=1.0(1)$~meV, while the elastic energy resolution was approximately 0.11~meV~\cite{Nikitin2023}.
No one-magnon branch is resolved between the elastic line and the gap, and the immediate vicinity of zero energy is dominated by the commensurate elastic contribution and its instrumental tail.

At higher energies the response becomes broader and less well described by a purely harmonic spin-wave picture.
This continuum-like part of the spectrum will be discussed separately below.

The constant-energy map in the $(h~k~0)$ plane helps separate true transverse dispersion from structure-factor effects.
As shown in Figs.~\ref{fig:brochantite_dynamics}(e,f), the intensity has a pronounced checkerboard-like modulation.
This pattern should not be interpreted as evidence for strong two-dimensional dispersion.
It is mainly a structure-factor effect caused by the zigzag geometry of the Cu chains.
The buckling of the chain folds the magnetic Brillouin zone and redistributes the neutron-scattering intensity in reciprocal space.
A similar effect has been discussed in other quasi-one-dimensional systems with buckled or zigzag chains, for example CoNb$_2$O$_6$~\cite{Cabrera2014}.
The INS data show that the dynamics are governed mainly by the chain direction, whereas the transverse directions primarily redistribute the spectral weight through the magnetic structure factor.
The main question remains why the magnetic modes are shifted from the commensurate positions. In the next subsection we discuss the uniform DM interaction as the dominant source of this effect.

\subsection{Uniform DM interaction and shifted spin-wave modes}

The DM interaction between two neighboring spins is written as
\begin{equation}
{\cal H}_{\rm DM}=-{\bf D}_{ij}\cdot({\bf S}_i\times{\bf S}_j),
\end{equation}
where the direction of ${\bf D}_{ij}$ is fixed by the local symmetry of the exchange path~\cite{Dzyaloshinsky1958,Moriya1960}.
In a spin chain, two limiting cases are usually discussed.
A staggered DM interaction alternates sign from bond to bond and tends to induce canting of the ordered moments.
A uniform DM interaction has the same direction on equivalent bonds and can favor spiral correlations.
When the DM vector is parallel to the easy axis, it shifts spin-wave modes with opposite angular momenta in opposite directions in reciprocal space~\cite{Bocquet2001,Gangadharaiah2008,Karimi2011,Halg2014}.

The latter case is realized in brochantite.
The low-energy spectrum can be described by an effective spin-$1/2$ XXZ chain model with an additional uniform DM interaction.
The Hamiltonian is given by
\begin{eqnarray}
\mathcal{H} &=& J_1\sum_i (S^x_iS^x_{i+1} +  S^y_iS^y_{i+1} + \delta S^z_iS^z_{i+1}) \nonumber \\
&+&  J_2\sum_i \mathbf{S}_i \cdot \mathbf{S}_{i+2} - D\sum_i (S^x_iS^y_{i+1} -  S^y_iS^x_{i+1}).
\label{XXZ}
\end{eqnarray}
Here, $J_1$ denotes the dominant exchange path within the zigzag Cu chain, $J_2$ denotes a secondary intrachain exchange path included in the minimal model, $\delta$ describes the easy-axis anisotropy, and $D$ is the uniform DM interaction.

The LSWT fit gives $J_1=10.6(2)$~meV, $J_2=0(2)$~meV, $\delta=1.05(1)$, and $D=3.0(2)$~meV.
The fitted value, $D\simeq0.28J_1$, is large enough to shift the two spin-wave branches away from the commensurate point.
In the minimal model, the observed incommensurability is caused primarily by the antisymmetric DM term, while competing symmetric exchange plays a secondary role.
This distinction matters because zigzag spin-chain systems are often discussed in terms of competing $J_1$-$J_2$ exchange models~\cite{Chubukov1991, Hikihara2008, Sudan2009}.
In brochantite, the INS data identify the uniform DM interaction as the dominant source of the shifted excitation minima and the incommensurate spin dynamics.

For a uniform DM interaction below the critical value, the momentum shift of the transverse modes can occur without destabilizing the commensurate static order.
In brochantite, the easy-axis anisotropy retains the commensurate ground state, while the uniform DM interaction acts most clearly on the transverse excitation spectrum.
The commensurate magnetic structure and the incommensurate excitation minima are therefore consistent within the same microscopic model.

The DM-induced shift observed in brochantite is closely related to asymmetric and nonreciprocal magnon dispersions reported in other magnetic systems with sizable DM interactions~\cite{Zakeri2010,Gitgeatpong2017}.
Brochantite differs in one respect.
Its crystallographic structure is centrosymmetric in the average $P2_1/a$ description, making magnon nonreciprocity unlikely.
The shifted excitation minima provide the clearest evidence for incommensurate spin dynamics, while the static magnetic structure remains commensurate.
Brochantite shows how the excitation spectrum can reveal  terms in the Hamiltonian that would otherwise remain hidden when looking at the  static magnetic order only.

\subsection{Field-Induced Transitions and Short-Range Correlations in Brochantite}

\begin{figure}[th]
\centerline{\includegraphics[width=0.9\textwidth]{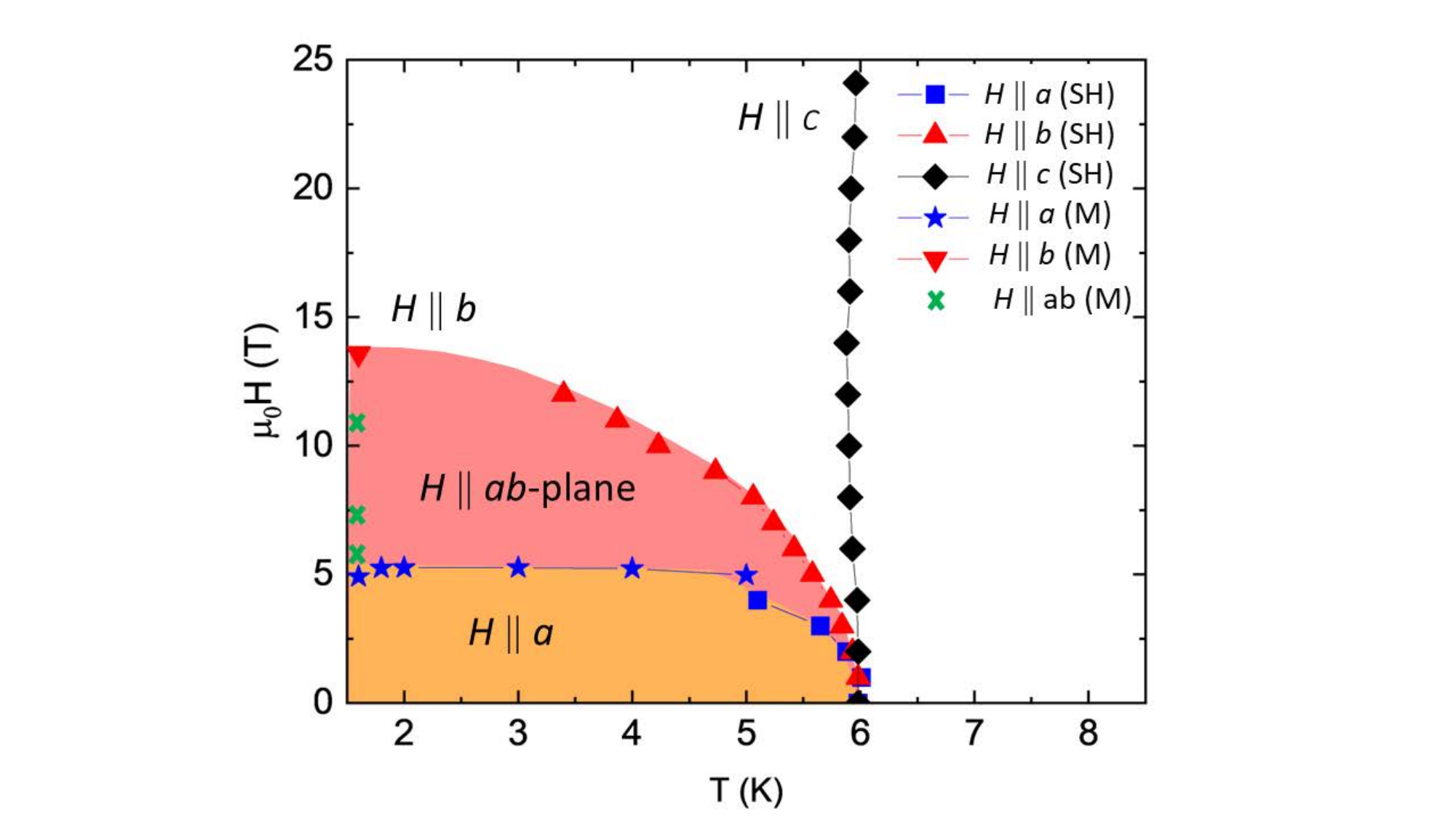}}
\caption{Magnetic $H$-$T$ phase diagram of brochantite \bro\ based on specific-heat (SH) and magnetization ($M$) measurements.
The AFM phase appears below $T_{\rm N}\simeq 6$~K in zero field.
For fields applied within the $ab$ plane, a field-induced transition is observed with a strongly direction-dependent critical field, $\mu_0 H_a\simeq 5$~T for $H\parallel a$ and $\mu_0 H_b\simeq 13.9$~T for $H\parallel b$.
For intermediate directions in the $ab$ plane, the critical field changes smoothly between these limits.
No field-induced anomaly is detected for $H\parallel c$ up to 24.1~T.
Solid lines are guides to the eye.
Adapted from Ref.~~\cite{Prokhnenko2026_brochantite}, licensed under Creative Commons Attribution 4.0.}
\label{fig:PhaseDia}
\end{figure}

The magnetic-field response provides an additional independent test of the microscopic model developed above.
The high-field phase diagram of brochantite was constructed using magnetization and specific-heat measurements for fields applied along the principal crystallographic directions and within the $ab$ plane, see Fig.~\ref{fig:PhaseDia}~\cite{Prokhnenko2026_brochantite}.
In zero field, the AFM phase appears below $T_{\rm N}\simeq 6$~K.
When the field is applied within the $ab$ plane, a field-induced transition is observed.
The critical field is strongly anisotropic.
It is about $\mu_0H_a\simeq 5$~T for $H\parallel a$ and about $\mu_0H_b\simeq 13.9$~T for $H\parallel b$.
For intermediate directions in the $ab$ plane, the transition field changes smoothly between these two limits.
This smooth angular evolution indicates that the field acts on one noncollinear magnetic system, rather than on two independent magnetic subsystems.

The behavior for $H\parallel c$ is different.
Field-induced anomalies are not detected up to 24.1~T, and the zero-field phase remains stable throughout the measured field range.
This is consistent with the ordered moments being confined to the $ab$ plane.

Effects of magnetic fields along two limiting in-plane directions have different character.
For $H\parallel b$, the transition is closer to a spin-flop-like response.
The critical field is relatively high, and the magnetization change is modest.
For $H\parallel a$, the transition occurs at a much lower field and is accompanied by a much larger change in magnetization.
This behavior differs from an ordinary spin-flop transition and points to another mechanism~~\cite{Nikitin2023, Nikitin2023-II, Prokhnenko2026_brochantite}. To look into this phenomenon in more detail, NMR measurements were performed.

$^1$H NMR probes the distribution of internal magnetic fields at the proton sites in brochantite.
For $H\parallel a^\ast$, the field-swept spectra start to change already below about 20~K, well above the long-range ordering temperature.
This indicates the development of quasi-static short-range AFM correlations above $T_{\rm N}$~\cite{Prokhnenko2026_brochantite}.
Below $T_{\rm N}$, the spectra broaden and split due to internal magnetic fields at the proton sites.
The resulting line shapes are too complex to be described by a simple collinear AFM structure, supporting the noncollinear order inferred from polarized neutron diffraction.

The multicomponent NMR spectra persist above the critical field $\mu_0H_a\simeq 5$~T.
Across the transition, the spectra do not return to a simple paramagnetic-like local-field distribution.
The structured line shape persists into the high-field regime, indicating that AFM correlations survive even where long-range order is suppressed.
This suggests that the high-field state for $H\parallel a^\ast$ is related to the short-range-correlated regime above $T_{\rm N}$, rather than to a conventional spin-flop state.
For $H\parallel b$, no comparable spectral evolution is observed above $T_{\rm N}$.
This difference is consistent with the strong anisotropy of the $H$-$T$ phase diagram.
The NMR spectra show that the field-induced state for $H\parallel a^\ast$ retains local AFM correlations and differs from a simple collinear high-field phase.

\subsection{Beyond the single-chain XXZ model}

The field-induced behavior of brochantite exposes the limits of the minimal chain description.
The low-energy INS spectrum can be described well by a spin-$1/2$ XXZ chain model with one dominant exchange path, easy-axis anisotropy, and a uniform DM interaction.
Within this model, the uniform DM term shifts the magnon-like branches away from the commensurate point and accounts for the observed incommensurate spin dynamics.
The same model is insufficient for the full static magnetic structure and for the strongly anisotropic high-field phase diagram.

Polarized neutron diffraction shows that the zero-field ordered state is noncollinear and confined mainly to the $ab$ plane.
Bulk measurements show that the critical field depends strongly on the in-plane field direction, while NMR indicates that short-range AFM correlations persist above the transition for $H\parallel a$.
These results require additional interactions beyond the dominant exchange along the zigzag chains.
In particular, weaker interchain couplings, anisotropic exchange terms, and possibly further-neighbor interactions within or between the corrugated Cu layers have to be included.

An isolated XXZ spin-chain description captures the dominant dynamics, but it is insufficient for the ordered and field-induced states.
The leading chain exchange controls the main energy scale and produces quasi-one-dimensional spin dynamics, while the uniform DM interaction shifts the excitation minima.
At the same time, weaker interactions select the commensurate noncollinear ground state and determine the field-induced phases.
Brochantite behaves almost one-dimensionally in its excitation spectrum, while its ordered and high-field states require the full low-symmetry exchange network.

\section{Aegirine: Helical Order, Three-Dimensional Exchange, and Field Evolution}
\label{Sec:Aeg}

Aegirine, NaFeSi$_2$O$_6$, is the large-spin counterpart to the two Cu-based minerals discussed above.
It belongs to the pyroxene family and contains Fe$^{3+}$ ions with spin $S=5/2$.
Therefore, quantum fluctuations play a much smaller role than in dioptase and brochantite, and the low-energy excitations can be treated more naturally within a semiclassical spin-wave picture.
Aegirine is also a natural multiferroic pyroxene with incommensurate helical order and a field response controlled by magnetic anisotropy.
The results discussed in this section are based on thermodynamic measurements, neutron diffraction, INS, and LSWT calculations.

\subsection{Zero-field helical order in the pyroxene lattice}

\begin{figure}[t!]
\centering
\includegraphics[width=0.6\textwidth]{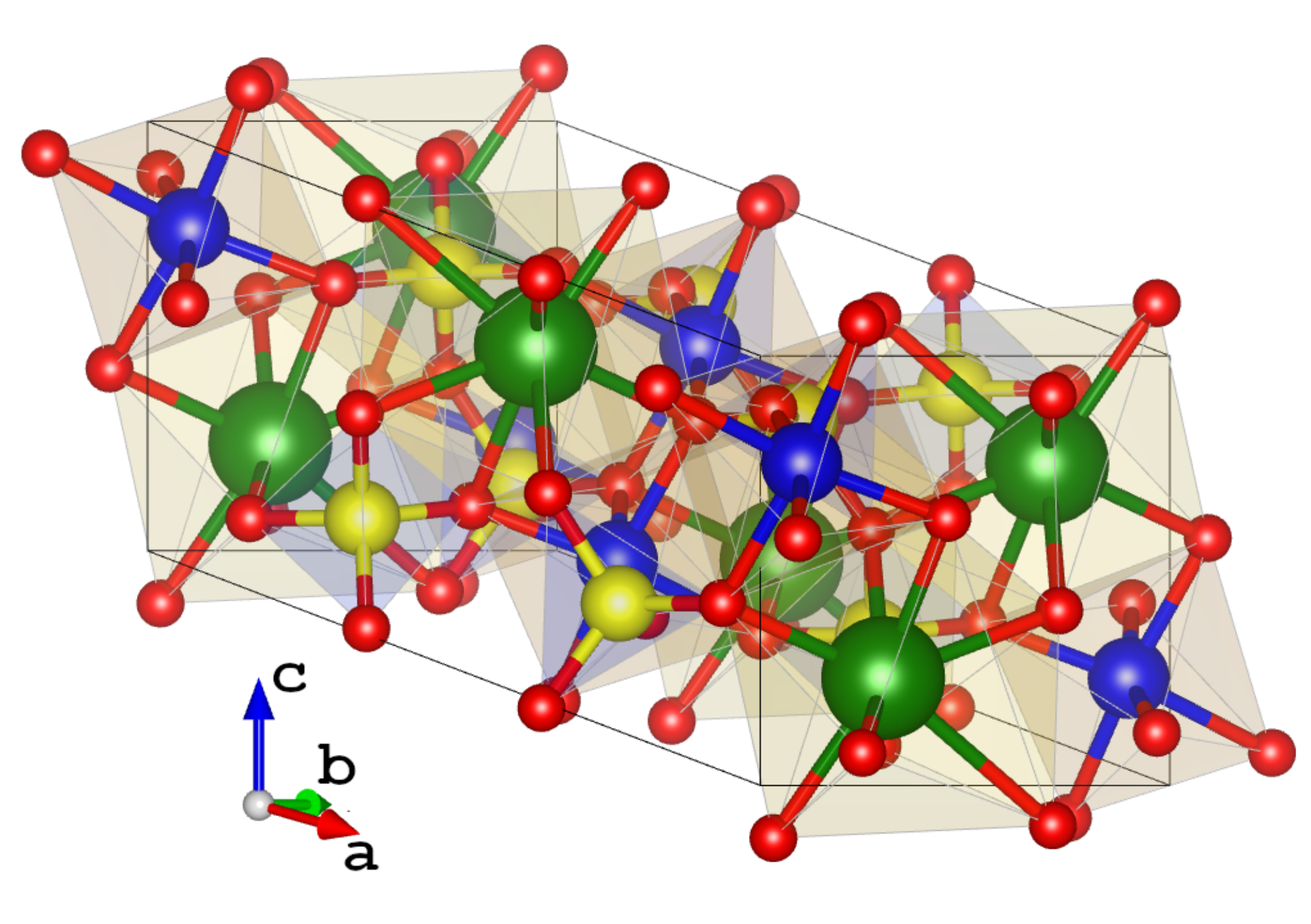}
\caption{
Crystal structure of aegirine \aeg.
Fe, Si, Na, and O atoms are shown in green, blue, yellow, and red, respectively.
The magnetic Fe$^{3+}$ ions form chains of edge-sharing FeO$_6$ octahedra running along the crystallographic $c$ direction.
Neighboring Fe chains are interconnected through SiO$_4$ tetrahedra, providing the structural pathways for the interchain magnetic interactions.
}
\label{fig:aegirine}
\end{figure}

Pyroxenes have the general formula $ATX_2$O$_6$, where $A$ is usually an alkali or alkaline-earth ion such as Li, Na, Ca, or Sr, $T$ is a magnetic transition-metal ion that occupies the octahedral site, and $X$ is Si or Ge in the tetrahedral chains.
They have attracted attention as magnetoelectric and multiferroic materials because several members show magnetic-field-dependent electric polarization, incommensurate magnetic order, or spin-driven ferroelectricity~\cite{Jodlauk2007,Streltsov2008,Ding2016}.
The magnetic ions in these compounds form chains of edge-sharing octahedra.
This structural motif naturally suggests low-dimensional magnetism, but the chains are often connected by additional exchange paths, which can produce frustrated or quasi-triangular magnetic networks.

Aegirine with $A={\rm Na}$, $T={\rm Fe}$, and $X={\rm Si}$, crystallizes in the monoclinic space group $C2/c$ with cell dimensions $a=9.68$~\AA, $b=8.83$~\AA, $c=5.30$~\AA, $\beta =107.3^{\circ}$~~\cite{Ballet1989}.
The crystal structure of aegirine is shown in Fig.~\ref{fig:aegirine} and the corresponding magnetic exchange network is summarized in Fig.~\ref{fig:networks}(f).
Magnetic Fe$^{3+}$ ions form chains of edge-sharing FeO$_6$ octahedra running along the crystallographic $c$ direction.
These chains are connected through two inequivalent interchain paths, usually denoted as $J_1$ and $J_2$.
The resulting magnetic network is a triangular-type arrangement of competing exchange interactions formed by coupled pyroxene chains.
This topology helps explain the incommensurate magnetic order.

Earlier work on NaFeSi$_2$O$_6$ established the sequence of magnetic transitions and the multiferroic coupling in this material~\cite{Baker2010,Redhammer2011,Baum2015}.
On cooling below $T_{\rm N1}\simeq 8.8$~K natural aegirine enters an incommensurate spin-density-wave state.
Below $T_{\rm N2}\simeq 5.8$~K, the magnetic structure becomes helical, with spins rotating
in the $ac$ plane.
The low-temperature helical phase is characterized by the incommensurate propagation vector
${\bf k}_{\rm ICM}=(0,0.77,0)$, as established by neutron diffraction and confirmed by recent elastic neutron scattering measurements~\cite{Baum2015,Prokhnenko2025}.
This helical state is the multiferroic phase of aegirine.
Similar competition between incommensurate magnetic order, anisotropy, and magnetoelectric coupling is also found in related pyroxenes, for example SrMnGe$_2$O$_6$ and NaFeGe$_2$O$_6$~\cite{Colin2020,Biesenkamp2021}.

Since aegirine combines incommensurate helical order with a frustrated exchange network of coupled pyroxene chains, the interchain exchange paths cannot be treated as a minor correction to the intrachain coupling. The exact exchange hierarchy has to be obtained from the spin dynamics.

\subsection{Spin dynamics and magnetic dimensionality}

\begin{figure}[th]
\centering
\includegraphics[width=0.95\textwidth]{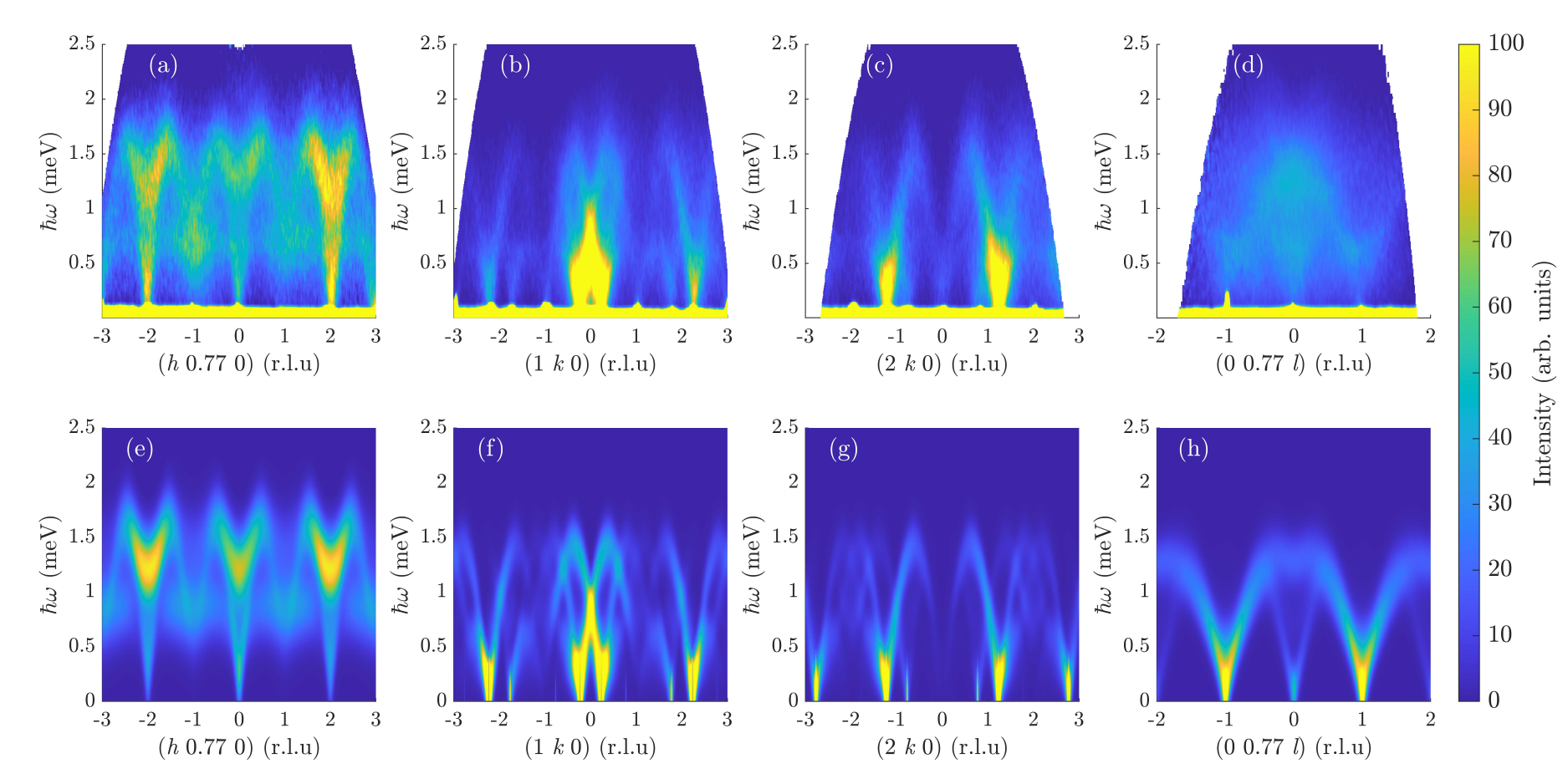}
\caption{
Spin dynamics of aegirine \aeg\ in the low-temperature helical phase at 1.7~K and zero field.
The INS spectra show spin-wave excitations emerging from the incommensurate magnetic Bragg positions and extending up to about 1.5~meV.
The corresponding LSWT calculations reproduce the main dispersion and spectral-weight distribution.
The fitted model contains one intrachain exchange interaction $J$ and two interchain interactions $J_1$ and $J_2$, together with a small easy-plane anisotropy.
Adapted from Ref.~\onlinecite{Prokhnenko2025} with permission from the American Physical Society.}
\label{fig:aegirine_spin_dynamics}
\end{figure}

While the magnetic structure of aegirine corresponds to the incommensurate helical order, it does not by itself determine the exchange hierarchy. This information comes from INS.
In the low-temperature helical phase, the magnetic excitations emerge from the incommensurate Bragg positions and extend up to about 1.5~meV as displayed in Fig.~\ref{fig:aegirine_spin_dynamics}~\cite{Prokhnenko2025}.
The modes are well defined and can be followed along the main reciprocal-space directions, making it possible to refine the microscopic spin Hamiltonian.
Since Fe$^{3+}$ carries spin $S=5/2$, the low-energy spectrum is naturally described within LSWT, in contrast to the Cu-based spin-$1/2$ minerals where continuum-like scattering is much more prominent.

The spin-wave spectrum was analyzed using a minimal Hamiltonian with one intrachain exchange interaction $J$, two inequivalent interchain exchanges $J_1$ and $J_2$, and a single-ion easy-plane anisotropy,
\begin{equation}
{\cal H} =
J\sum_{\langle i,j\rangle} {\bf S}_i\cdot{\bf S}_j
+
J_1\sum_{\langle i,j\rangle_1} {\bf S}_i\cdot{\bf S}_j
+
J_2\sum_{\langle i,j\rangle_2} {\bf S}_i\cdot{\bf S}_j
+
D\sum_i (S_i^b)^2 .
\label{eq:aegirine_hamiltonian}
\end{equation}
Here, $J$ denotes the exchange along the pyroxene chains, while $J_1$ and $J_2$ connect neighboring chains through two inequivalent interchain paths. The positive anisotropy $D$ penalizes the $b$-axis spin component and confines the ordered moments mainly to the $ac$ plane. The comparison between experiment and LSWT gives $J=0.142(2)$~meV, $J_1=0.083(1)$~meV, $J_2=0.186(1)$~meV, and $D=0.020(6)$~meV~\cite{Prokhnenko2025}.
All three exchange interactions are comparable in magnitude, and the largest one is the interchain coupling $J_2$.
The exchange hierarchy is the main result of the spin-dynamics analysis.
Although the pyroxene structure contains chains of FeO$_6$ octahedra, the magnetic interactions are not quasi-one-dimensional.
The interchain paths are too strong to be treated as a weak perturbation to an isolated-chain model.
Instead, aegirine should be viewed as a three-dimensional frustrated magnet built from coupled pyroxene chains.
This conclusion is also consistent with the observed magnon dispersion, which is sizable along all principal reciprocal-space directions, see  Fig.~\ref{fig:aegirine_spin_dynamics}.

Aegirine shows that the magnetic dimensionality cannot be inferred from the chain-like crystal structure alone.
The presence of structural chains does not guarantee one-dimensional magnetic behavior.
For pyroxenes, the geometry of the interchain superexchange paths can be as important as the intrachain path itself.
The magnetic dimensionality therefore has to be determined from the excitation spectrum and microscopic modeling, rather than inferred from the crystal structure alone.

\subsection{Magnetic-field evolution of the helical state}

The field-dependent measurements provide an independent test of the spin Hamiltonian obtained from the zero-field INS data~\cite{Prokhnenko2025,Prokhnenko2026_aegirine}.
For $H\parallel c$, the field lies within the $ac$ spin-rotation plane of the zero-field helix and is transverse to the incommensurate propagation vector ${\bf k}_{\rm ICM}=(0,0.77,0)$~\cite{Baum2015,Prokhnenko2025}.
In this geometry, the classical theory of helical magnets predicts a continuous distortion of the helix toward a fan-like state, rather than a conical state~\cite{Nagamiya1968,Johnston2017}.

\begin{figure}[t]
\centering
\includegraphics[width=1.0\linewidth]{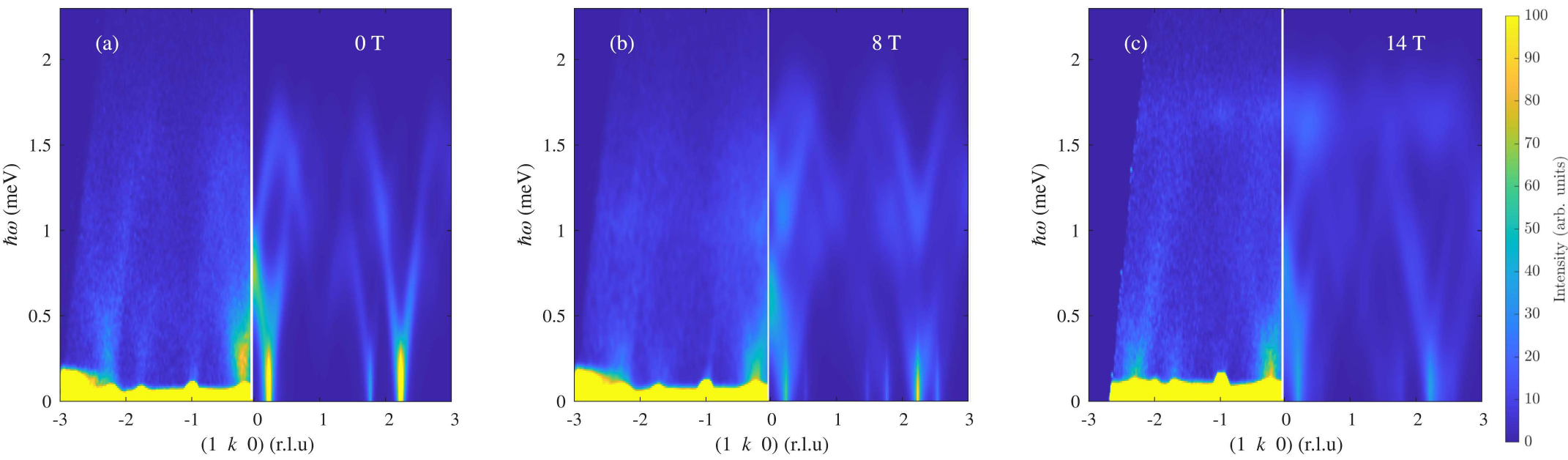}
  \caption{Inelastic neutron-scattering intensity maps of aegirine \aeg\ measured and calculated along the $(1,k,0)$ direction for magnetic fields $\mu_0H=0$, 8, and 14~T.
Panels (a)-(c) correspond to 0, 8, and 14~T, respectively.
In each panel, the left part shows the experimental INS spectrum, while the right part shows the corresponding calculated intensity.
The calculated intensities are scaled to the experimental color scale.}
  \label{fig_1k0}
\end{figure}

Experimentally, magnetization grows smoothly with field and approaches saturation near $H_{\rm sat}\simeq 35$~T.
Elastic neutron scattering shows the same continuous evolution.
With increasing field, the intensity of the incommensurate magnetic satellites is progressively suppressed, while the magnetic intensity at commensurate positions grows~\cite{Prokhnenko2026_aegirine}.
In reciprocal space this corresponds to the reduction of the modulated helical component and the growth of a uniform field-induced magnetization.
No abrupt change of magnetic periodicity is observed in the measured field range up to 8~T.

The INS spectrum measured up to 14~T follows the same field evolution, see Fig.~\ref{fig_1k0}.
The magnetic intensity near the incommensurate wave vectors decreases with field, and the magnon branches split.
The splitting is of the order expected from the Zeeman energy for Fe$^{3+}$.
The calculated spectra reproduce the main field-induced changes, although the measured excitations are broader than the harmonic spin-wave result, especially at high field~\cite{Prokhnenko2026_aegirine}.
This extra broadening suggests damping effects beyond the harmonic spin-wave description.

\begin{figure}[t!]
\centering
\includegraphics[width=0.90\textwidth]{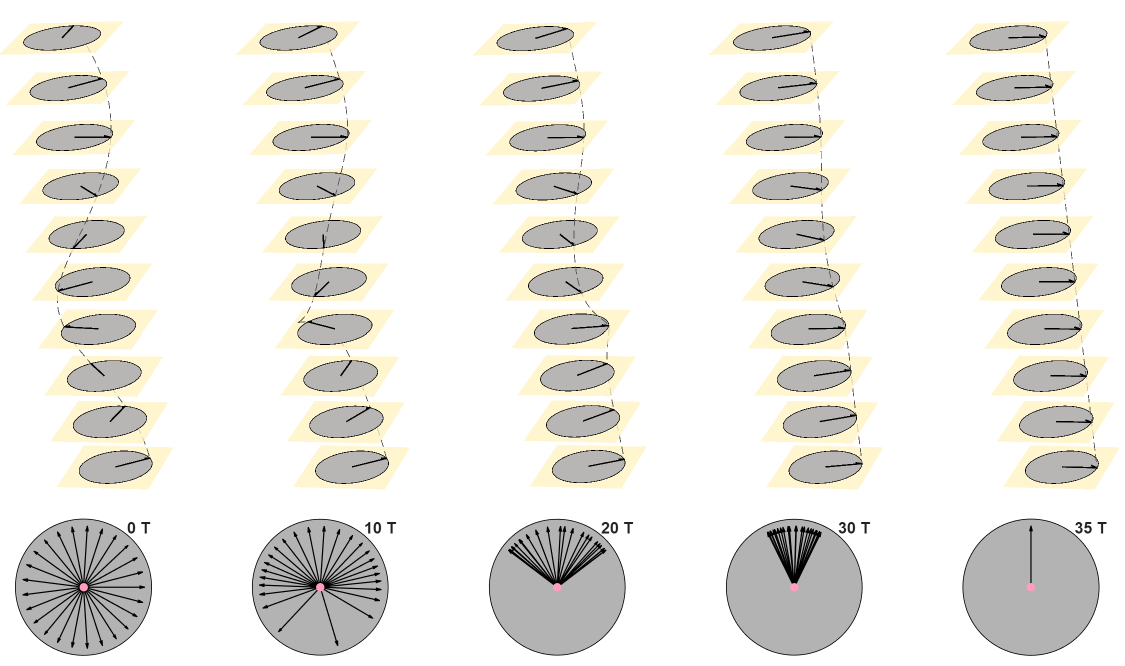}
\caption{
Calculated magnetic-field evolution of the helical state in aegirine \aeg\ for $H\parallel c$. Schematic magnetic structures as viewed (top) perpendicular and (bottom) along the $b$ axis.
The field is applied within the spin-rotation plane of the zero-field helix.
With increasing field, the spin directions are progressively concentrated around the field direction, producing a fan-like noncollinear state.
Near $H_{\rm sat}\simeq 35$~T, the modulated component collapses and the spins become collinear with the applied field.
}
\label{fig:aegirine_field_evolution}
\end{figure}

The calculated spin configurations are shown in Fig.~\ref{fig:aegirine_field_evolution}.
At zero field, the spins form a helix in the $ac$ plane.
As the field increases, the rotation becomes increasingly anharmonic.
The spins spend more of the modulation period close to the field direction, while the transverse rotating component is reduced.
The intermediate-field state is fan-like and noncollinear.
Near saturation, the angular spread collapses and the system becomes collinear.

This helix-to-fan evolution is consistent with the classical theory of helical magnets in a transverse magnetic field~\cite{Nagamiya1968,Johnston2017}.
Related field-induced helix, helifan, and fan-type structures have been reported in rare-earth helimagnets such as Ho and Dy, as well as in Eu-based helical antiferromagnets~\cite{Kosugi2003, Szary2016, Yu2015, Sangeetha2016, Kim2023}.
In aegirine, however, the field scale is not reproduced by the zero-field Hamiltonian alone.
To describe magnetization, magnetic Bragg intensities, and field-dependent spin-wave spectra, the model requires an additional easy-axis exchange anisotropy along the $c$ direction~\cite{Prokhnenko2026_aegirine}.
This anisotropy selects a preferred direction within the spin-rotation plane and controls how rapidly the helix is distorted by the field.

Thus, aegirine directly shows how high-field measurements uncover the terms in the Hamiltonian to which zero-field neutron spectroscopy remains insensitive.
The zero-field spin dynamics reveal a three-dimensional frustrated exchange network, despite the chain-like pyroxene structure.
The field evolution isolates the role of anisotropic exchange.
This anisotropic exchange controls the transformation from helical order to the fan-like state and then to the field-induced collinear phase.

\section{Comparison and Outlook}

Dioptase, brochantite, and aegirine are chemically different, but the same problem appears in each case.
In all three cases, the crystal structure contains magnetic units that appear low-dimensional.
Dioptase contains spiral Cu chains, brochantite contains zigzag Cu chains, and aegirine contains chains of FeO$_6$ octahedra.
The actual magnetic behavior is controlled by the main structural motifs together with weaker exchange paths, anisotropic interactions, local symmetry, and magnetic field.

Structural and magnetic dimensionality are not the same.
Black dioptase is closest to the spin-$1/2$ Heisenberg-chain limit.
Its intrachain exchange is much larger than the interchain coupling, and its excitation spectrum has a broad continuum-like character.
Green dioptase has the same basic spiral-chain motif, but stronger interchain coupling and local easy-axis geometry make its behavior less ideal.
Brochantite is quasi-one-dimensional in its dominant spin dynamics, but its commensurate noncollinear ground state and field-induced phases require additional interchain and anisotropic interactions.
Aegirine gives the clearest counterexample to a simple structural interpretation.
The pyroxene structure contains chains, but the exchange constants extracted from the spin-wave spectrum show a three-dimensional magnetic network.

The Cu-based minerals and the Fe-based pyroxene also fall into different spin regimes.
In dioptase and brochantite, quantum effects are essential.
They appear through reduced ordered moments, broad magnetic continua, and a strong separation between the short-range correlation scale and the long-range ordering temperature.
In aegirine, Fe$^{3+}$ carries spin $S=5/2$, and the low-energy excitations are well described by LSWT.
Nevertheless, the magnetic behavior of aegirine is controlled by the interplay of comparable exchange interactions and anisotropy terms, which stabilize the incommensurate helical state and govern its evolution in magnetic field.

Anisotropy plays a different role in each material.
In green dioptase, local easy-axis directions transform the expected spin-flop transition into a smooth crossover.
In brochantite, the uniform DM interaction shifts the excitation minima away from the commensurate zone center and produces incommensurate spin dynamics on top of a commensurate ordered state.
At the same time, weaker anisotropic and interchain terms are needed to explain the noncollinear ground state and the anisotropic field-induced transitions.
In aegirine, anisotropic exchange controls the field scale of the helix-to-fan transformation.
Anisotropy sets key energy scales and field responses in all three families.

Magnetic field provides a particularly sensitive test of the proposed microscopic models.
In green dioptase, bulk magnetization alone suggests a spin-flop transition, while neutron diffraction shows a continuous evolution of the spin structure.
In brochantite, the field-induced transition depends strongly on the in-plane field direction, and NMR shows that the high-field state for $H\parallel a$ retains short-range AFM correlations.
In aegirine, the field suppresses the incommensurate helical component, enhances the uniform magnetization, splits the magnon branches, and drives the system toward a fan-like state.
In all three cases, the field response reveals interactions that are not obvious from zero-field bulk measurements alone.

Neutron scattering is essential in these materials.
Bulk measurements determine transition temperatures, field scales, and anisotropy, but they do not uniquely determine the magnetic structure or exchange hierarchy.
Elastic and polarized neutron diffraction give the magnetic propagation vectors and ordered spin arrangements.
INS gives the excitation spectra needed to build microscopic models.

Several open directions remain.
For black dioptase, more detailed theoretical modeling of the continuum, including weak confinement and anisotropy, would be useful.
For brochantite, the main challenge is to construct a full microscopic Hamiltonian that explains both the incommensurate spin dynamics and the noncollinear ground state, as well as the strongly anisotropic field-induced phases.
High-field INS would be especially valuable for testing whether the excitation spectrum in the field-induced phases remains quasi-one-dimensional or develops a different character.
For aegirine, future neutron diffraction in higher steady magnetic fields could directly search for weak higher harmonics expected for the fan-like state and further test the role of anisotropic exchange.
Overall, natural minerals provide large single crystals and low-symmetry magnetic systems for testing ideal spin models.
Weak exchange paths, anisotropy, local symmetry, and magnetic field can strongly change the behavior expected from the simplest models.
They are valuable model materials for studying quantum fluctuations and chiral spin dynamics in real compounds, especially when magnetic field drives the system into noncollinear states.

\begin{acknowledgments}

We are grateful to S. E. Nikitin, L. M. Anovitz, H. Nojiri, K. Kaneko, C. Tabata, M. Fujita and the coauthors of the original studies for their important contributions to the work reviewed here.
O.P. acknowledges the GIMRT Program of the Institute for Materials Research, Tohoku University (Proposal Nos. 202305-HMKPB-0517, 202403-HMKPB-0513, 202305-CNKXX-0508, 202403-CNKXX-0503, 202603-QBKNE-0501, 202605-RDKGE-0526).
A.P. acknowledges support from the U.S. Department of Energy (DOE), Office of Science, Basic Energy Sciences, Scientific User Facilities Division.
This research used resources at the Spallation Neutron Source, a DOE Office of Science User Facility operated by Oak Ridge National Laboratory.
The experiments at the JRR-3 research reactor (JAEA, Tokai, Japan) were performed under the US-Japan Cooperative Program on Neutron Scattering and Proposal No. D1101.
This manuscript has been authored by UT-Batelle, LLC, under contract DE-AC05-00OR22725 with the US Department of Energy (DOE). The US government retains and the publisher, by accepting the article for publication, acknowledges that the US government retains a nonexclusive, paid-up, irrevocable, worldwide license to publish or reproduce the published form of this manuscript, or allow others to do so, for US government purposes. DOE will provide public access to these results of federally sponsored research in accordance with the DOE Public Access Plan (http://energy.gov/downloads/doe-public-access-plan).

\end{acknowledgments}

\section*{ORCID}

\noindent Andrey Podlesnyak - \url{https://orcid.org/0000-0001-9366-6319}

\noindent Oleksandr Prokhnenko - \url{https://orcid.org/0000-0002-5376-1765}

\bibliographystyle{apsrev4-2}
\bibliography{mplb}

\end{document}